\documentclass[aps,pra,reprint,amsmath,amssymb,floatfix]{revtex4-2}
\usepackage{graphicx}
\usepackage{array}[=2016-10-06]
\usepackage[english]{babel}
\usepackage{hyperref}
\begin{document}

\title{Analytical distributions for the resonant electron trident process in a strong monochromatic electromagnetic wave}

\author{M.V. Shakhov}
\email{mr.shachov@gmail.com}
\author{S.P. Roshchupkin}
\email{serg9rsp@gmail.com}
\author{V.V. Dubov}
\email{vicvicdub@mail.ru}
\affiliation{Peter the Great St. Petersburg Polytechnic University, Saint-Petersburg, Russian Federation}

\begin{abstract}
We investigate the resonant electron trident process in a strong circularly polarized monochromatic wave for unequal energies of the electron and positron in the produced pair. Under resonant conditions, the intermediate gamma quantum goes on a mass shell. As a result, the original process, which is of second order in the fine-structure constant, effectively factorizes into two first-order processes: the nonlinear Compton effect and nonlinear Breit--Wheeler pair production. We derive the energy distributions of the final particles, namely, the Compton and Breit--Wheeler spectra, together with the total resonant process rate. Regularization of the resonant photon propagator results in an averaged resonant profile function that substantially affects the Compton-electron and Breit--Wheeler-positron spectra. The results are compared with the corresponding design distributions for electron--laser facilities. We show that resonant reaction rates can substantially exceed the corresponding rates outside the resonant region by several orders of magnitude.
\end{abstract}


\maketitle

\section{Introduction}

Experimental studies of strong-field quantum electrodynamics (QED) rely on collisions of relativistic particles with intense electromagnetic radiation. The field is enhanced in the particle rest frame, making nonlinear effects appreciable at laboratory field strengths far below the critical Schwinger field. The SLAC E144 experiment observed nonlinear effects in Compton scattering of 46.6 GeV electrons \cite{ref1}, followed by positron production in multiphoton interactions \cite{ref2}. A detailed analysis of the electron, photon, and positron signals was presented in \cite{ref3}. The observed pair production was interpreted in terms of the sequential emission of a high-energy photon and its conversion into an electron--positron pair in the laser field.

The next stage involves all-optical configurations in which a laser-accelerated electron beam collides with an intense pulse. Articles~\cite{ref4} and \cite{ref5} reported experimental evidence of radiation reaction and the quantum nature of emission in such collisions.

The LUXE experiment at the European XFEL has been designed to investigate the transition from the multiphoton to the nonperturbative regime. Its physics program and expected results are described in ~\cite{ref6} and \cite{ref7}. The program includes electron--laser and photon--laser modes, measurements of nonlinear Compton radiation and pair production, and studies of the nonlinear trident process. The complementary E320 program at FACET-II uses collisions of approximately 10 GeV electrons with intense laser pulses \cite{ref8}. A 2026 collaboration report presented measurements of shifted Compton edges and the transition to a quasicontinuous spectrum, while identifying the measurement of nonlinear Breit--Wheeler pair production as ongoing work \cite{ref9}. Thus, existing measurements and the programs of new facilities require a consistent description of photon emission, pair production, and processes of second order in the fine-structure constant.

The theoretical description of charged particles interacting with a plane wave is based on the exact Volkov solutions \cite{ref10}, which incorporate the external field without expanding in its amplitude. Nikishov and Ritus obtained the probabilities of the nonlinear Compton effect (NCE), the nonlinear Breit--Wheeler process (NBWP), and other elementary processes in a plane wave \cite{ref11}. Compton scattering in an intense wave was also studied by Brown and Kibble \cite{ref12}; multiphoton features of radiation and pair production were considered in ~\cite{ref13}. In NCE, an electron emits a high-energy photon while exchanging energy and momentum with the external wave.

Comparisons of the nonlinear Compton effect (NCE) with experimental measurements require the finite duration of the laser pulse to be taken into account. Descriptions of this process in a pulsed field and the effects of ultrashort intense pulses on the observed spectrum are given in ~\cite{ref14,ref15}. The framework of approximations for QED in intense background fields and their domains of validity are systematically reviewed in ~\cite{ref16}.

The nonlinear Breit--Wheeler process (NBWP) is the production of an electron--positron pair by a high-energy photon in a wave field. Multiphoton absorption in this reaction and its exact description for a circularly polarized wave are discussed in ~\cite{ref17,ref18}. The effects of finite pulse duration, which broaden the harmonic structure and enhance subthreshold pair production, are analyzed in ~\cite{ref19,ref20,ref21}.

Nonlinear processes also provide access to general quantum properties of particles and laser fields. Spin and polarization degrees of freedom in NCE and NBWP are studied in detail in ~\cite{ref22,ref23,ref24}, while high-energy regimes and sequential incoherent emission events with electron recoil are considered in ~\cite{ref25,ref26}. Extensions beyond the plane-wave approximation for tightly focused beams, applied to the crossing-related NBWP and NCE processes, and the domain of validity of the locally constant field approximation (LCFA) are discussed in ~\cite{ref27,ref28,ref29,ref30}.

Resonant QED processes in an external wave occur when an intermediate particle goes on a mass shell, allowing a second-order reaction to be represented as a sequence of two first-order processes. Such resonances were first investigated by Oleinik in electron--electron scattering and photon scattering by an electron in a laser field \cite{ref31,ref32}. Regularization of the propagator pole leading to a Breit--Wigner profile, stimulated bremsstrahlung, and two-photon Compton scattering are analyzed in ~\cite{ref33,ref34,ref35,ref36}. Resonant electron--electron scattering, the Compton effect, pair photoproduction, and electron bremsstrahlung on nuclei in plane monochromatic and pulsed fields are studied in detail in the reviews \cite{ref37,ref38} and papers \cite{ref39,ref40,ref41}.

The nonlinear electron trident process in constant crossed and laser fields, including the identification of the two-step channel as a particular limit of the full amplitude, is studied in ~\cite{ref42,ref43,ref44,ref45}. The separation of real- and virtual-photon contributions, the roles of exchange and interference terms, and the effects of polarization and beam geometry are considered in ~\cite{ref46,ref47,ref48,ref49,ref50}. Gauge invariance, the effects of pulse duration and envelope, the transition to the locally constant field approximation, and the scaling of the positron yield are discussed in ~\cite{ref51,ref52,ref53,ref54,ref55}. The construction of sequential contributions from elementary processes and a locally monochromatic description of two-step trident pair production including spin and polarization are presented in ~\cite{ref56,ref57,ref58}. The high-energy limit, resummation of radiation-reaction corrections, backgrounds beyond plane waves, cutting rules, and two-vertex processes in pulse trains are discussed in ~\cite{ref59,ref60,ref61,ref62,ref63}.

In our previous studies \cite{ref64,ref65}, we investigated the resonant electron trident process in a strong circularly polarized monochromatic wave for equal energies of the electron and positron in the produced pair.

The present study extends this resonant approximation to unequal energies of the pair particles, in contrast to the general calculations of the complete trident process in ~\cite{ref44,ref49,ref51,ref53}.

Throughout this paper, we use relativistic units, $\hbar =c=1$.

\section{Process parameters and basic approximations}

We choose the four-potential of the external electromagnetic field to describe a plane circularly polarized monochromatic wave propagating along the $z$ axis \cite{ref10}:

\begin{equation}A\left(\varphi \right)=\frac { F } { \omega  }\cdot \left(e_{ x }  \cos \varphi \pm e_{ y }  \sin \varphi \right),\label{eq1}\end{equation}

\begin{equation}\varphi =\left(kx\right)=\omega \left(t-z\right).\label{eq2}\end{equation}

Here, $F$ is the electric field strength, $\omega$ is the wave frequency, $k=\left(\omega ,k\right)$ is the wave four-vector, and $e_{ x,y }  =\left(0,e_{ x,y }  \right)$ are the polarization four-vectors of the external field. The main classical parameter of the problem is the relativistically invariant intensity parameter

\begin{equation}\eta =\frac { eF } { m\omega  },\label{eq3}\end{equation}

which is numerically equal to the work done by the field over a reduced wavelength divided by the electron rest energy ($e$ and $m$ are the electron charge and mass). The problem also involves the relativistically invariant Breit--Wheeler quantum parameter $\left(\varepsilon _{ i }  \right)$\cite{ref18,ref64}:

\begin{equation}\varepsilon _{ i }  =\frac { \left(kp_{ i }  \right) } { 2m_{ * }  ^{ 2 } }.\label{eq4}\end{equation}

Here, $p_{ i }  =\left(E_{ i }  ,p_{ i }  \right)$ is the initial-electron four-momentum, and $m_{ * }$ is the effective electron mass in the circularly polarized wave \eqref{eq1}:

\begin{equation}m_{ * }  =m\sqrt[] { 1+\eta   ^{ 2 } }.\label{eq5}\end{equation}

Additional relativistically invariant parameters describe the final particles: the scattered electron and the electron and positron of the produced pair:

\begin{equation}\varepsilon _{ f }  =\frac { \left(kp_{ f }  \right) } { 2m_{ * }  ^{ 2 } }, \varepsilon _{ \pm  }  =\frac { \left(kp_{ \pm  }  \right) } { 2m_{ * }  ^{ 2 } }.\label{eq6}\end{equation}

Here, $p_{ f }  =\left(E_{ f }  ,p_{ f }  \right)$ and $p_{ \pm  }  =\left(E_{ \pm  }  ,p_{ \pm  }  \right)$ are the four-momenta of the scattered electron and the pair electron and positron, respectively. We consider ultrarelativistic energies for the initial electron $\left(E_{ i }  \right)$ and the final particles: the scattered electron $\left(E_{ f }  \right)$ and the pair electron and positron $\left(E_{ \mp  }  \right)$.

\begin{equation}E_{ j }  >>m, j=i,f,\mp.\label{eq7}\end{equation}

Condition \eqref{eq7} implies that the final particles are emitted predominantly within a narrow cone along the initial-electron momentum. We assume that this cone lies far from the propagation direction of the external electromagnetic wave; otherwise, the resonances disappear \cite{ref64,ref65}. The angles between the momenta of the initial electron $\left(p_{ i }  \right)$, the scattered electron $\left(p_{ f }  \right)$, and the pair electron (positron) $\left(p_{ \mp  }  \right)$ must therefore satisfy

\begin{equation}\theta _{ f }  \equiv \angle \left(p_{ i }  ,p_{ f }  \right)\ll 1, \quad \theta _{ \pm  }  \equiv \angle \left(p_{ + }  ,p_{ - }  \right)\ll 1,\label{eq8}\end{equation}

\begin{equation}\theta _{ i }  \equiv \angle \left(p_{ i }  ,k\right)\sim1, \quad \angle \left(p_{ j }  ,k\right)\approx   \theta _{ i }  , \quad j=f,\mp.\label{eq9}\end{equation}

We also assume that the classical parameter $\eta$ is bounded from above by the following condition \cite{ref64,ref65}:

\begin{equation}\eta  <  < \min \left(\frac { E_{ f }   } { m },\frac { E_{ \pm  }   } { m }\right)~.\label{eq10}\end{equation}

The subsequent treatment of the resonant process is therefore valid at sufficiently high wave intensities. However, the field strength must remain below the critical Schwinger field, $F_{ * }  =m  ^{ 2 }/e\simeq 4.41\times 10  ^{ 13 }$ V/cm.

Under the kinematic conditions \eqref{eq7}--\eqref{eq9}, the NBWP quantum parameter \eqref{eq4} and the quantum parameters \eqref{eq6} have a simple physical meaning. They are the ratios of the corresponding initial- or final-particle energies to the characteristic Breit--Wheeler quantum energy $\left(\omega _{ BW }  \right)$\cite{ref64,ref65}:

\begin{equation}\varepsilon _{ i }  =\frac { E_{ i }   } { \omega _{ BW }   }, \quad \varepsilon _{ f }  =\frac { E_{ f }   } { \omega _{ BW }   }, \quad \varepsilon _{ \pm  }  =\frac { E_{ \pm  }   } { \omega _{ BW }   },\label{eq11}\end{equation}

\begin{equation}\omega _{ BW }  =\frac { m  ^{ 2 }\left(1+\eta   ^{ 2 }\right) } { \omega \sin   ^{ 2 }\left(\frac { \theta _{ i }   } { 2 }\right) }.\label{eq12}\end{equation}

Equation \eqref{eq12} shows that the characteristic Breit--Wheeler quantum energy is inversely proportional to the frequency $\left(\omega \right)$, increases with the intensity of the external electromagnetic wave $\left(I\sim\eta   ^{ 2 }\right)$, and depends on the angle between the wave momentum and the initial-particle momentum. The characteristic Breit--Wheeler energy thus provides a natural normalization for the initial- and final-particle energies. We normalize the particle emission angles using $\omega _{ BW }$:

\begin{equation}\delta _{ f }  ^{ 2 }=\frac { \omega _{ BW }  ^{ 2 }\theta _{ f }  ^{ 2 } } { 4m_{ * }  ^{ 2 } }, \quad \delta _{ \pm  }  ^{ 2 }=\frac { \omega _{ BW }  ^{ 2 }\theta _{ \pm  }  ^{ 2 } } { 4m_{ * }  ^{ 2 } }.\label{eq13}\end{equation}

Note that, for $\theta _{ i }  \to 0$, the characteristic energy obeys $\omega _{ BW }  \to \infty$. Consequently, the quantum parameters satisfy $\varepsilon _{ i }  \to 0,~\varepsilon _{ f }  \to 0,~\varepsilon _{ \pm  }  \to 0$, and the Oleinik resonances disappear \cite{ref64,ref65}.

We further assume that the characteristic Breit--Wheeler energy is much greater than the electron rest energy,

\begin{equation}\frac { \omega _{ BW }   } { m }\sim\frac { m } { \omega  }\left(1+\eta   ^{ 2 }\right)>>1.\label{eq14}\end{equation}

Condition \eqref{eq14} constrains the joint choice of external-wave frequency, intensity parameter, and collision geometry.

\section{Resonant kinematics}

\begin{figure}[t]
\centering
\includegraphics[width=\columnwidth]{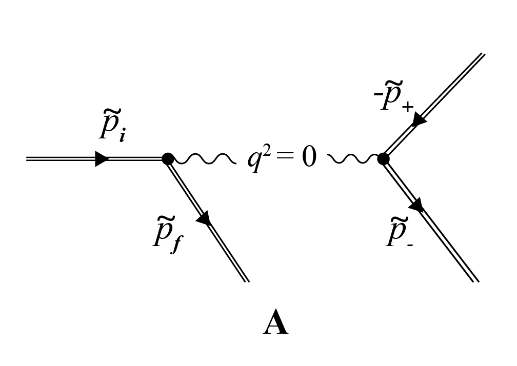}
\caption{Feynman diagram of channel A of resonant electron trident pair production.}
\label{fig1}
\end{figure}

Under resonant conditions, the intermediate gamma quantum becomes real, giving rise to Oleinik resonances \cite{ref31,ref32}. The original process, which is of second order in the fine-structure constant in the wave field, then effectively factorizes into two first-order processes: the nonlinear Compton effect at the first vertex \cite{ref11,ref12,ref13} and nonlinear Breit--Wheeler pair production at the second vertex \cite{ref17,ref18}. The Feynman diagram of the resonant process is shown in Fig.~\ref{fig1}.

\begin{equation}q  ^{ 2 }=0.\label{eq15}\end{equation}

We consider the resonant channel $A$. Under the resonant condition \eqref{eq15}, four-momentum conservation at the first and second vertices of the Feynman diagram (see Fig.~\ref{fig1}) gives

\begin{equation}\widetilde{p}_{ i }  +r_{ 1 }  k=q+\widetilde{p}_{ f },\label{eq16}\end{equation}

\begin{equation}q+r_{ 2 }  k=\widetilde{p}_{ + }  +\widetilde{p}_{ - }.\label{eq17}\end{equation}

Here, $\widetilde{p}_{ i }$ and $\widetilde{p}_{ f }  ,~\widetilde{p}_{ \pm  }$ are the quasi-four-momenta of the initial and final particles in the circularly polarized wave \eqref{eq1}:

\begin{equation}\widetilde{p}_{ j }  =p_{ j }  +\eta   ^{ 2 }\frac { m  ^{ 2 } } { 2\left(kp_{ j }  \right) }k, \quad j=i,f,\pm.\label{eq18}\end{equation}

Since $\widetilde{p}_{ i,f }  ^{ 2 }=\widetilde{p}_{ \pm  }  ^{ 2 }=m_{ * }  ^{ 2 }$ and $q  ^{ 2 }=k  ^{ 2 }=0$, Eqs.~\eqref{eq16} and \eqref{eq17} hold for $r_{ 1 }  \ge 1$ and $r_{ 2 }  \ge 1$. Equation \eqref{eq16} expresses four-momentum conservation for NCE, whereas Eq.~\eqref{eq17} expresses four-momentum conservation for NBWP.

\subsection{Resonant energy of the Compton electron}

At the first vertex, the final electron is the electron scattered in the nonlinear Compton effect NCE. We refer to it as the Compton electron. Combining four-momentum conservation \eqref{eq16} with the resonant condition \eqref{eq15} gives the following resonant relativistically invariant relation for the initial- and Compton-electron four-momenta in the plane electromagnetic wave:

\begin{equation}\begin{gathered}1+2r_{ 1 }  \left(\varepsilon _{ i }  -\varepsilon _{ f }  \right)= \\ =\frac { \left(p_{ i }  p_{ f }  \right) } { m_{ * }  ^{ 2 } }+\frac { \eta   ^{ 2 } } { 2\left(1+\eta   ^{ 2 }\right) }\left(\frac { \varepsilon _{ i }   } { \varepsilon _{ f }   }+\frac { \varepsilon _{ f }   } { \varepsilon _{ i }   }\right).\end{gathered}\label{eq19}\end{equation}

Here, the relativistically invariant parameters $\varepsilon _{ i }$ and $\varepsilon _{ f }$ are defined by Eqs.~\eqref{eq4} and \eqref{eq6}. Under the kinematic conditions \eqref{eq7}--\eqref{eq9}, and using Eqs.~\eqref{eq11}--\eqref{eq13}, Eq.~\eqref{eq19} yields the following relation between the squared ultrarelativistic angular parameter of the Compton electron and the initial- and Compton-electron energies:

\begin{equation}\delta _{ f }  ^{ 2 }=\frac { \left(\varepsilon _{ i }  -\varepsilon _{ f }  \right) } { \varepsilon _{ i }  \varepsilon _{ f }   }\left(r_{ 1 }  -\frac { \left(\varepsilon _{ i }  -\varepsilon _{ f }  \right) } { 4\varepsilon _{ i }  \varepsilon _{ f }   }\right).\label{eq20}\end{equation}

The parameters $\varepsilon _{ i }$, $\varepsilon _{ f }$, and $\delta _{ f }  ^{ 2 }$ are defined by Eqs.~\eqref{eq11} and \eqref{eq13}, respectively. Equation \eqref{eq20} is quadratic in the Compton-electron energy:

\begin{equation}\varepsilon _{ f }  =\frac { 1+2r_{ 1 }  \varepsilon _{ i }  \left(1\pm \sqrt{ 1-\frac { \delta _{ f }  ^{ 2 } } { r_{ 1 }  ^{ 2 } } }\right) } { 4\left(\delta _{ f }  ^{ 2 }\varepsilon _{ i }  +r_{ 1 }  \right)+\varepsilon _{ i }  ^{ -1 } }.\label{eq21}\end{equation}

The radicand in Eq.~\eqref{eq21} must be nonnegative. This imposes the following condition on the Compton-electron emission angle:

\begin{equation}0\le \delta _{ f }  ^{ 2 }\le r_{ 1 }  ^{ 2 }.\label{eq22}\end{equation}

The first-vertex solutions \eqref{eq21} give two branches of the Compton-electron energy: the lower branch, with the minus sign before the square root, and the upper branch, with the plus sign. For the lower branch, we obtain

\begin{equation}\varepsilon _{ f\left(d\right) }  =\frac { 1+2r_{ 1 }  \varepsilon _{ i }  \left(1-\sqrt[] { 1-\frac { \delta _{ f\left(d\right) }  ^{ 2 } } { r_{ 1 }  ^{ 2 } } }\right) } { 4\left(\delta _{ f\left(d\right) }  ^{ 2 }\varepsilon _{ i }  +r_{ 1 }  \right)+\varepsilon _{ i }  ^{ -1 } },\label{eq23}\end{equation}

The Compton-electron energy is physically admissible throughout the allowed angular range \eqref{eq22}. Its minimum and intermediate values are

\begin{equation}\varepsilon _{ f\left(d\right)\min  }  =\frac { \varepsilon _{ i }   } { 1+4r_{ 1 }  \varepsilon _{ i }   }, \quad \varepsilon _{ fint }  =\frac { \varepsilon _{ i }   } { 1+2r_{ 1 }  \varepsilon _{ i }   }.\label{eq24}\end{equation}

Using Eq.~\eqref{eq24}, we can express the Compton-electron energy in terms of the function $\rho _{ f\left(d\right) }$:

\begin{equation}\varepsilon _{ f\left(d\right) }  =\frac { \varepsilon _{ i }   } { 1+4\frac { r_{ 1 }  \varepsilon _{ i }   } { \rho _{ f\left(d\right) }   } }, \quad 1\le \rho _{ f\left(d\right) }  \le 2,\label{eq25}\end{equation}

where $\rho _{ f\left(d\right) }$ varies from one to two as the Compton-electron emission angle increases from its minimum to its maximum, and is given by

\begin{equation}\rho _{ f\left(d\right) }  =2r_{ 1 }  \varepsilon _{ i }  \frac { 1+2r_{ 1 }  \varepsilon _{ i }  \left(1-\sqrt[] { 1-\frac { \delta _{ f\left(d\right) }  ^{ 2 } } { r_{ 1 }  ^{ 2 } } }\right) } { 2\delta _{ f\left(d\right) }  ^{ 2 }\varepsilon _{ i }  ^{ 2 }+r_{ 1 }  \varepsilon _{ i }  \left(1+\sqrt[] { 1-\frac { \delta _{ f\left(d\right) }  ^{ 2 } } { r_{ 1 }  ^{ 2 } } }\right) }.\label{eq26}\end{equation}

We now consider the upper branch of the Compton-electron energy at the first vertex.

\begin{equation}\varepsilon _{ f\left(u\right) }  =\frac { 1+2r_{ 1 }  \varepsilon _{ i }  \left(1+\sqrt[] { 1-\frac { \delta _{ f\left(u\right) }  ^{ 2 } } { r_{ 1 }  ^{ 2 } } }\right) } { 4\left(\delta _{ f\left(u\right) }  ^{ 2 }\varepsilon _{ i }  +r_{ 1 }  \right)+\varepsilon _{ i }  ^{ -1 } }.\label{eq27}\end{equation}

The emission angle varies within the interval

\begin{equation}\delta _{ f\left(u\right)\min  }  ^{ 2 }\le \delta _{ f\left(u\right) }  ^{ 2 }\le r_{ 1 }  ^{ 2 }.\label{eq28}\end{equation}

On the upper energy branch, setting $\delta _{ f\left(u\right) }  ^{ 2 }=0$ in Eq.~\eqref{eq27} yields the unphysical first-vertex energy $\varepsilon _{ f\left(\max\right) }  =\varepsilon _{ i }$. The minimum Compton-electron emission angle $\delta _{ f\left(u\right)\min  }  ^{ 2 }$, which corresponds to the maximum Compton-electron energy, must be determined by additionally accounting for the nonlinear Breit--Wheeler process at the second vertex.

We express the upper-branch Compton-electron energy in the form \eqref{eq25}:

\begin{equation}\varepsilon _{ f\left(u\right) }  =\frac { \varepsilon _{ i }   } { 1+4\frac { r_{ 1 }  \varepsilon _{ i }   } { \rho _{ f\left(u\right) }   } }, \quad 2\le \rho _{ f\left(u\right) }  \le \rho _{ f\left(u\right)\max }  .\label{eq29}\end{equation}

Equations \eqref{eq27} and \eqref{eq29} readily give the relation between $\rho _{ f\left(u\right) }$ and the ultrarelativistic angular parameter of the Compton electron, $\delta _{ f\left(u\right) }  ^{ 2 }$.

\begin{equation}\rho _{ f\left(u\right) }  =4r_{ 1 }  \varepsilon _{ i }  \frac { 1+2r_{ 1 }  \varepsilon _{ i }  \left(1+\sqrt[] { 1-\frac { \delta _{ f\left(u\right) }  ^{ 2 } } { r_{ 1 }  ^{ 2 } } }\right) } { 4\delta _{ f\left(u\right) }  ^{ 2 }\varepsilon _{ i }  ^{ 2 }+2r_{ 1 }  \varepsilon _{ i }  \left(1-\sqrt[] { 1-\frac { \delta _{ f\left(u\right) }  ^{ 2 } } { r_{ 1 }  ^{ 2 } } }\right) }.\label{eq30}\end{equation}

The upper \eqref{eq29} and lower \eqref{eq25} branches of the Compton-electron energy can be combined into a single expression:

\begin{equation}\varepsilon _{ f }  =\frac { \varepsilon _{ i }   } { 1+4\frac { r_{ 1 }  \varepsilon _{ i }   } { \rho _{ f }   } }, \quad 1\le \rho _{ f }  \le \rho _{ f\max }  .\label{eq31}\end{equation}

The function $\rho _{ f }$ then varies over two intervals, depending on the ultrarelativistic angular parameter of the Compton electron:

\begin{equation} \begin{cases} 1\le \rho _{ f }  \le 2,\quad  \rm{if }\ \rho _{ f }  =\rho _{ f\left(d\right) }  , \\ 2\le \rho _{ f }  \le \rho _{ f\max }  ,\quad { \rm{ if } }\ \rho _{ f }  =\rho _{ f\left(u\right) }  .\end{cases}\label{eq32}\end{equation}

The maximum value $\rho _{ f\max }$ can only be determined from an additional condition at the second vertex.

Thus, as $\rho _{ f }$ increases from one to $\rho _{ f\max }$ in Eq.~\eqref{eq32}, the Compton-electron energy varies from its minimum to its maximum:

\begin{equation}\varepsilon _{ f\min }  \le \varepsilon _{ f }  \le \varepsilon _{ f\max },\label{eq33}\end{equation}

\begin{equation}\varepsilon _{ f\min }  =\frac { \varepsilon _{ i }   } { 1+4r_{ 1 }  \varepsilon _{ i }   }, \quad \varepsilon _{ f\max }  =\frac { \varepsilon _{ i }   } { 1+\frac { 4r_{ 1 }  \varepsilon _{ i }   } { \rho _{ f\max }   } }.\label{eq34}\end{equation}

\subsection{Resonant energy of the Breit--Wheeler positron (electron)}

At the second vertex, an electron and a positron are produced in the nonlinear Breit--Wheeler process (NBWP). We refer to them as the Breit--Wheeler electron and positron. Combining four-momentum conservation at the second vertex \eqref{eq17} with the resonant condition \eqref{eq15} gives the following resonant relativistically invariant relation for the electron--positron four-momenta in the plane electromagnetic wave:

\begin{equation}\begin{gathered}2r_{ 2 }  \left(\varepsilon _{ + }  +\varepsilon _{ - }  \right)= \\ =\left[1+\frac { \left(p_{ + }  p_{ - }  \right) } { m_{ * }  ^{ 2 } }\right]+\frac { \eta   ^{ 2 } } { 2\left(1+\eta   ^{ 2 }\right) }\left(\frac { \varepsilon _{ + }   } { \varepsilon _{ - }   }+\frac { \varepsilon _{ - }   } { \varepsilon _{ + }   }\right).\end{gathered}\label{eq35}\end{equation}

Here, the relativistically invariant parameters $\varepsilon _{ \pm  }$ are defined by Eq.~\eqref{eq6}. Equation \eqref{eq35} is invariant under interchange of the Breit--Wheeler electron and positron four-momenta, $\left(p_{ + }  \leftrightarrow p_{ - }  \right)$. In our papers \cite{ref64,ref65}, we studied in detail the case of equal Breit--Wheeler electron and positron energies, $\left(E_{ + }  =E_{ - }  \right)$. Here, we consider unequal energies of these particles. Under the kinematic conditions \eqref{eq7}--\eqref{eq9}, and using Eqs.~\eqref{eq11}--\eqref{eq13}, Eq.~\eqref{eq35} yields the following relation between the squared ultrarelativistic angular parameter of the pair and the Breit--Wheeler electron and positron energies:

\begin{equation}\delta _{ \pm  }  ^{ 2 }=\frac { \left(\varepsilon _{ + }  +\varepsilon _{ - }  \right) } { \varepsilon _{ + }  \varepsilon _{ - }   }\left[r_{ 2 }  -\frac { \left(\varepsilon _{ + }  +\varepsilon _{ - }  \right) } { 4\varepsilon _{ + }  \varepsilon _{ - }   }\right].\label{eq36}\end{equation}

The Breit--Wheeler electron energy can be expressed using total energy conservation in the ultrarelativistic approximation \eqref{eq7}--\eqref{eq10}. We obtain

\begin{equation}\varepsilon _{ - }  =\varepsilon _{ \gamma  }  -\varepsilon _{ + }  .\label{eq37}\end{equation}

Here, $\varepsilon _{ \gamma  }$ is the intermediate gamma-quantum energy, determined by the initial- and Compton-electron energies:

\begin{equation}\varepsilon _{ \gamma  }  =\varepsilon _{ i }  -\varepsilon _{ f }.\label{eq38}\end{equation}

The intermediate gamma-quantum energy is shared equally between the Breit--Wheeler electron and positron when their energies are equal:

\begin{equation}\varepsilon _{ - }  =\varepsilon _{ + }  =\frac { \varepsilon _{ \gamma  }   } { 2 }.\label{eq39}\end{equation}

In this paper, we allow the Breit--Wheeler electron and positron energies to differ from $\frac { \varepsilon _{ \gamma  }   } { 2 }$. Using Eq.~\eqref{eq31} for the Compton-electron energy, we can express the intermediate gamma-quantum energy \eqref{eq38} in terms of $\rho _{ f }$:

\begin{equation}\varepsilon _{ \gamma  }  =\varepsilon _{ i }  \left(1+\frac { \rho _{ f }   } { 4r_{ 1 }  \varepsilon _{ i }   }\right)  ^{ -1 },  \quad 1\le \rho _{ f }  \le \rho _{ f\max }  .\label{eq40}\end{equation}

Depending on the Compton-electron emission angle, the intermediate gamma-quantum energy varies within the interval

\begin{equation}\varepsilon _{ \gamma \min  }  \le \varepsilon _{ \gamma  }  \le \varepsilon _{ \gamma \max }  ,\label{eq41}\end{equation}

where

\begin{equation}\begin{gathered} 
\varepsilon _{ \gamma \min  }  =\varepsilon _{ i }  \left(1+\frac { \rho _{ f\max }   } { 4r_{ 1 }  \varepsilon _{ i }   }\right)  ^{ -1 }, \\ \rho _{ f\max }  >2 \varepsilon _{ \gamma \max }  =\varepsilon _{ i }  \left(1+\frac { 1 } { 4r_{ 1 }  \varepsilon _{ i }   }\right)  ^{ -1 }.\end{gathered}\label{eq42}\end{equation}

Using Eq.~\eqref{eq37} for the Breit--Wheeler electron energy, Eq.~\eqref{eq36} relates the squared ultrarelativistic angular parameter of the pair to the Breit--Wheeler positron energy and the intermediate gamma-quantum energy:

\begin{equation}\delta _{ \pm  }  ^{ 2 }=\frac { \varepsilon _{ \gamma  }   } { \varepsilon _{ + }  \left(\varepsilon _{ \gamma  }  -\varepsilon _{ + }  \right) }\left[r_{ 2 }  -\frac { \varepsilon _{ \gamma  }   } { 4\varepsilon _{ + }  \left(\varepsilon _{ \gamma  }  -\varepsilon _{ + }  \right) }\right].\label{eq43}\end{equation}

In general, Eq.~\eqref{eq43} is quartic in the Breit--Wheeler positron energy. We consider Eq.~\eqref{eq43} successively for the pair opening angles $\delta _{ \pm  }  ^{ 2 }=0$ and $\delta _{ \pm  }  ^{ 2 }\ne 0$.

\subsubsection{Breit--Wheeler positron energies at zero pair opening angle}

For zero pair opening angle, $\left(\delta _{ \pm  }  ^{ 2 }=0\right)$, Eq.~\eqref{eq43} becomes quadratic in the Breit--Wheeler positron energy $\varepsilon _{ + }  ^{ \left(0\right) }$. The Breit--Wheeler positron and electron energies are therefore

\begin{equation}\varepsilon _{ + }  ^{ \left(0\right) }=\frac { \varepsilon _{ \gamma  }   } { 2 }\left(1\pm \gamma _{ f }  \right),  \quad \varepsilon _{ - }  ^{ \left(0\right) }=\frac { \varepsilon _{ \gamma  }   } { 2 }\left(1\mp \gamma _{ f }  \right),\label{eq44}\end{equation}

where

\begin{equation}\gamma _{ f }  =\sqrt[] { 1-\frac { 1 } { r_{ 2 }  \varepsilon _{ \gamma  }   } }=\sqrt[] { 1-\frac { 1+\frac { \rho _{ f }   } { \left(4r_{ 1 }  \varepsilon _{ i }  \right) } } { r_{ 2 }  \varepsilon _{ i }   } }.\label{eq45}\end{equation}

Equations \eqref{eq44} and \eqref{eq45} show that the Breit--Wheeler positron and electron energies are symmetric about $\varepsilon _{ \gamma  }  /2$. The radicand in Eq.~\eqref{eq45} must be nonnegative. This imposes an upper bound on $\rho _{ f }$:

\begin{equation}\rho _{ f }  \le 4r_{ 1 }  \varepsilon _{ i }  \left(r_{ 2 }  \varepsilon _{ i }  -1\right).\label{eq46}\end{equation}

Equality on the right-hand side of Eq.~\eqref{eq46} is attained at the maximum value $\rho _{ f }  =\rho _{ f\max }$:

\begin{equation}\rho _{ f\max }  =4r_{ 1 }  \varepsilon _{ i }  \left(r_{ 2 }  \varepsilon _{ i }  -1\right)>2.\label{eq47}\end{equation}

Equation \eqref{eq46} gives the following condition on the number of wave photons absorbed at the second vertex as a function of the Compton-electron emission angle:

\begin{equation}r_{ 2 }  \ge r_{ sh }  ^{ \left(0\right) }\left(\rho _{ f }  \right), \quad r_{ sh }  ^{ \left(0\right) }\left(\rho _{ f }  \right)=\left\lceil \zeta _{ i }  ^{ \left(0\right) }\left(\rho _{ f }  \right)\right\rceil ,\label{eq48}\end{equation}

where

\begin{equation}\zeta _{ i }  ^{ \left(0\right) }\left(\rho _{ f }  \right)=\frac { 1 } { \varepsilon _{ i }   }\left(1+\frac { \rho _{ f }   } { 4r_{ 1 }  \varepsilon _{ i }   }\right).\label{eq49}\end{equation}

In Eq.~\eqref{eq49}, the function $\rho _{ f }$ varies from one to $\rho _{ f\max }  >2$, as given by Eq.~\eqref{eq47}. The threshold number of wave photons varies within the interval

\begin{equation}r_{ sh\left(\min \right) }  ^{ \left(0\right) }\le r_{ sh }  ^{ \left(0\right) }\left(\rho _{ f }  \right)\le r_{ sh\left(\max\right) }  ^{ \left(0\right) },\label{eq50}\end{equation}

where

\begin{equation}
\begin{gathered}
  r_{ sh\left(\min \right) }  ^{ \left(0\right) }=\left\lceil \frac { 1 } { \varepsilon _{ i }   }\left(1+\frac { 1 } { 4r_{ 1 }  \varepsilon _{ i }   }\right)\right\rceil ,\\ r_{ sh\left(\max\right) }  ^{ \left(0\right) }=\left\lceil \frac { 1 } { \varepsilon _{ i }   }\left(1+\frac { 1 } { 2r_{ 1 }  \varepsilon _{ i }   }\right)\right\rceil   .
\end{gathered}
\label{eq51}\end{equation}

The symbol $\left\lceil \zeta _{ i }  ^{ \left(0\right) }\left(\rho _{ f }  \right)\right\rceil$ denotes rounding $\zeta _{ i }  ^{ \left(0\right) }\left(\rho _{ f }  \right)$ upward to the nearest integer. Equations \eqref{eq44}--\eqref{eq51} completely determine the Breit--Wheeler positron and electron energies at zero opening angle.

Substituting Eq.~\eqref{eq47} into Eqs.~\eqref{eq34} and \eqref{eq42} gives the maximum Compton-electron energy and the minimum intermediate gamma-quantum energy:

\begin{equation}\varepsilon _{ f\max }  =\left(\varepsilon _{ i }  -\frac { 1 } { r_{ 2 }   }\right), \varepsilon _{ \gamma \min  }  =\frac { 1 } { r_{ 2 }   }.\label{eq52}\end{equation}

As the intermediate gamma-quantum energy decreases, i.e., as $\rho _{ f }  \to \rho _{ f\max }$ increases, the deviation of the Breit--Wheeler positron (electron) energy from $\frac { \varepsilon _{ \gamma  }   } { 2 }$ decreases. At $\rho _{ f }  =\rho _{ f\max }$, the Breit--Wheeler positron and electron energies become equal to one-half of the minimum energy $\varepsilon _{ \gamma \min  }$ given by Eq.~\eqref{eq52}.

We determine the initial-electron energies for which the threshold number of absorbed wave photons starts from unity throughout the range of Compton-electron emission angles, or equivalently of $\rho _{ f }$. In this case, $r_{ sh\left(\max\right) }  ^{ \left(0\right) }=1$ in Eq.~\eqref{eq51}. The initial-electron energy must therefore satisfy

\begin{equation}\varepsilon _{ i }  >\varepsilon _{ * }  ^{ \left(0\right) }=\frac { 1 } { 2 }\left(1+\sqrt[] { 1+\frac { 2 } { r_{ 1 }   } }\right), \ \left(r_{ 1 }  \ge 1,~r_{ 2 }  \ge 1\right).\label{eq53}\end{equation}

For $r_{ 1 }  =1$, we have $\varepsilon _{ * }  ^{ \left(0\right) }\approx 1.366$. As the initial-electron energy decreases, $\left(\varepsilon _{ i }   < \varepsilon _{ * }  ^{ \left(0\right) }\right)$, the threshold number $r_{ sh\left(\max\right) }  ^{ \left(0\right) }$ increases rapidly according to Eq.~\eqref{eq48}. For $\varepsilon _{ i }   <  < 1$, the threshold number of absorbed photons becomes very large, $\left(r_{ sh\left(\max\right) }  ^{ \left(0\right) }\sim\varepsilon _{ i }  ^{ -2 }>>1\right)$. This increasing threshold characterizes multiphoton kinematics.

To conclude this subsection, when condition \eqref{eq53} is satisfied, the numbers of wave photons absorbed at the first and second vertices can both start from unity: $r_{ 1 }  \ge 1$ and $r_{ 2 }  \ge 1$. This condition determines whether the lowest harmonics are accessible at zero pair opening angle. At lower energies, the threshold harmonic orders increase.

\subsubsection{Breit--Wheeler positron energies at nonzero pair opening angle}

For a nonzero pair opening angle, $\left(\delta _{ \pm  }  ^{ 2 }\ne 0\right)$, Eq.~\eqref{eq43} is quartic in the Breit--Wheeler positron energy $\varepsilon _{ + }$. Straightforward algebra gives four solutions for this energy:

\begin{equation}\varepsilon _{ + }  =\frac { \varepsilon _{ \gamma  }   } { 2 }\left[1\pm \sqrt[] { 1-\frac { 2r_{ 2 }   } { \varepsilon _{ \gamma  }  \delta _{ \pm  }  ^{ 2 } }\left(1\pm \sqrt[] { 1-\frac { \delta _{ \pm  }  ^{ 2 } } { r_{ 2 }  ^{ 2 } } }\right) }\right],\ \delta _{ \pm  }  ^{ 2 }\ne 0.\label{eq54}\end{equation}

In Eq.~\eqref{eq54}, the two choices of the signs $\left(\pm \right)$ before the outer square root give Breit--Wheeler positron energies symmetric about the mean energy. The two choices of the signs $\left(\pm \right)$ before the inner square root correspond to different pair opening angles. The sign $\left(+\right)$ corresponds to the lower positron-energy branch, while $\left(-\right)$ corresponds to the upper branch. On the upper branch, the Breit--Wheeler positron energy is defined throughout the allowed angular range. As $\delta _{ \pm \left(u\right) }  ^{ 2 }\to 0$, the solution is nonsingular and coincides with the zero-angle solution \eqref{eq44}.

\begin{equation}0\le \delta _{ \pm \left(u\right) }  ^{ 2 }\le r_{ 2 }  ^{ 2 },\label{eq55}\end{equation}

\begin{equation}\varepsilon _{ +\left(u\right) }  =\frac { \varepsilon _{ \gamma  }   } { 2 }\left[1\pm \sqrt[] { 1-\frac { 2r_{ 2 }   } { \varepsilon _{ \gamma  }  \delta _{ \pm \left(u\right) }  ^{ 2 } }\left(1-\sqrt[] { 1-\frac { \delta _{ \pm \left(u\right) }  ^{ 2 } } { r_{ 2 }  ^{ 2 } } }\right) }\right].\label{eq56}\end{equation}

At zero and maximum pair opening angles, \eqref{eq55}, the upper-branch Breit--Wheeler positron energy is

\begin{equation}
\begin{gathered}
   \varepsilon _{ +\left(u\right)1 }  =\varepsilon _{ + }  ^{ \left(0\right) }=\frac { \varepsilon _{ \gamma  }   } { 2 }\left[1\pm \sqrt[] { 1-\frac { 1 } { r_{ 2 }  \varepsilon _{ \gamma  }   } }\right],\\ \varepsilon _{ +\left(u\right)2 }  =\frac { \varepsilon _{ \gamma  }   } { 2 }\left[1\pm \sqrt[] { 1-\frac { 2 } { r_{ 2 }  \varepsilon _{ \gamma  }   } }\right]. 
\end{gathered}
\label{eq57}\end{equation}

Using Eq.~\eqref{eq57}, we can express the upper-branch Breit--Wheeler positron energy in terms of $\rho _{ +\left(u\right) }$:

\begin{equation}\varepsilon _{ +\left(u\right) }  =\frac { \varepsilon _{ \gamma  }   } { 2 }\left[1\pm \sqrt[] { 1-\frac { \rho _{ +\left(u\right) }   } { r_{ 2 }  \varepsilon _{ \gamma  }   } }\right], \quad 1\le \rho _{ +\left(u\right) }  \le 2.\label{eq58}\end{equation}

The function $\rho _{ +\left(u\right) }$ is related to the pair angular parameter $\delta _{ \pm \left(u\right) }  ^{ 2 }$ by

\begin{equation}\rho _{ +\left(u\right) }  =\frac { 2r_{ 2 }  ^{ 2 } } { \delta _{ \pm \left(u\right) }  ^{ 2 } }\left(1-\sqrt[] { 1-\frac { \delta _{ \pm \left(u\right) }  ^{ 2 } } { r_{ 2 }  ^{ 2 } } }\right).\label{eq59}\end{equation}

On the lower Breit--Wheeler positron-energy branch, however, the pair opening angle cannot vanish: $\delta _{ \pm \left(d\right) }  ^{ 2 }\to \delta _{ \pm \left(d\right)\min  }  ^{ 2 }\ne 0$. Equation \eqref{eq54} gives the lower-branch Breit--Wheeler positron energy as

\begin{equation}
\begin{gathered}
    \varepsilon _{ +\left(d\right) }  =\frac { \varepsilon _{ \gamma  }   } { 2 }\left[1\pm \sqrt[] { 1-\frac { 2r_{ 2 }   } { \varepsilon _{ \gamma  }  \delta _{ \pm \left(d\right) }  ^{ 2 } }\left(1+\sqrt[] { 1-\frac { \delta _{ \pm \left(d\right) }  ^{ 2 } } { r_{ 2 }  ^{ 2 } } }\right) }\right], \\ \delta _{ \pm \left(d\right)\min  }  ^{ 2 }\le \delta _{ \pm \left(d\right) }  ^{ 2 }\le r_{ 2 }  ^{ 2 }.
\end{gathered}\label{eq60}\end{equation}

We write Eq.~\eqref{eq60} in the form \eqref{eq58}:

\begin{equation}\varepsilon _{ +\left(d\right) }  =\frac { \varepsilon _{ \gamma  }   } { 2 }\left[1\pm \sqrt[] { 1-\frac { \rho _{ +\left(d\right) }   } { r_{ 2 }  \varepsilon _{ \gamma  }   } }\right], \quad 2\le \rho _{ +\left(d\right) }  \le \rho _{ +\max }  .\label{eq61}\end{equation}

Here, $\rho _{ +\max }$ corresponds to the minimum pair opening angle $\delta _{ \pm \left(d\right)\min  }  ^{ 2 }$, and $\rho _{ +\left(d\right) }$ is related to the ultrarelativistic pair angular parameter $\delta _{ \pm \left(u\right) }  ^{ 2 }$ by

\begin{equation}\rho _{ +\left(d\right) }  =\frac { 2r_{ 2 }  ^{ 2 } } { \delta _{ \pm \left(d\right) }  ^{ 2 } }\left(1+\sqrt[] { 1-\frac { \delta _{ \pm \left(d\right) }  ^{ 2 } } { r_{ 2 }  ^{ 2 } } }\right).\label{eq62}\end{equation}

Equations \eqref{eq58} and \eqref{eq61} can be combined into a single expression valid throughout the pair angular range:

\begin{equation}\varepsilon _{ + }  =\frac { \varepsilon _{ \gamma  }   } { 2 }\left[1\pm \sqrt[] { 1-\frac { \rho _{ + }   } { r_{ 2 }  \varepsilon _{ \gamma  }   } }\right].\label{eq63}\end{equation}

The parameter $\rho _{ + }$ takes the following values, depending on the Breit--Wheeler positron-energy branch:

\begin{equation} \begin{cases}1\le \rho _{ + }  \le 2, \quad \rho _{ + }  =\rho _{ +\left(u\right) }  , \\ 2\le \rho _{ + }  \le \rho _{ +\max }  , \quad  \rho _{ + }  =\rho _{ +\left(d\right) }  .\end{cases}\label{eq64}\end{equation}

The radicand in Eq.~\eqref{eq63} must be nonnegative. Thus, $\rho _{ + }$ is bounded from above:

\begin{equation}1\le \rho _{ + }  \le r_{ 2 }  \varepsilon _{ \gamma  }  =\frac { r_{ 2 }  \varepsilon _{ i }   } { 1+\frac { \rho _{ f }   } { \left(4r_{ 1 }  \varepsilon _{ i }  \right) } }.\label{eq65}\end{equation}

The range of $\rho _{ + }$ therefore depends on the Compton-electron energy. For the minimum intermediate gamma-quantum energy, corresponding to the maximum Compton-electron energy, $\rho _{ f }  =\rho _{ f\max }$, we have $\rho _{ + }  =1$. Equation \eqref{eq65} then gives

\begin{equation}\frac { r_{ 2 }  \varepsilon _{ i }   } { 1+\frac { \rho _{ f\max }   } { \left(4r_{ 1 }  \varepsilon _{ i }  \right) } }=1.\label{eq66}\end{equation}

As expected, this gives an expression for $\rho _{ f\max }$ identical to Eq.~\eqref{eq47} for zero pair opening angle. Conversely, the right-hand side of Eq.~\eqref{eq65} is maximal when the Compton-electron energy is minimal, $\left(\rho _{ f }  =1\right)$. Equation \eqref{eq65} then gives the following upper bound on $\rho _{ + }$:

\begin{equation}\rho _{ + }  \le \frac { r_{ 2 }  \varepsilon _{ i }   } { 1+\frac { 1 } { \left(4r_{ 1 }  \varepsilon _{ i }  \right) } }.\label{eq67}\end{equation}

Equality is attained at $\rho _{ + }  =\rho _{ +\max }$:

\begin{equation}\rho _{ +\max }  =\frac { r_{ 2 }  \varepsilon _{ i }   } { 1+\frac { 1 } { \left(4r_{ 1 }  \varepsilon _{ i }  \right) } }>2.\label{eq68}\end{equation}

Equation \eqref{eq67} imposes the following condition on the number of wave photons absorbed at the second vertex as a function of the pair opening angle:

\begin{equation}r_{ 2 }  \ge r_{ sh }  \left(\rho _{ + }  \right), \quad r_{ sh }  \left(\rho _{ + }  \right)=\left\lceil \zeta _{ i }  \left(\rho _{ + }  \right)\right\rceil ,\label{eq69}\end{equation}

where

\begin{equation}\zeta _{ i }  \left(\rho _{ + }  \right)=\frac { \rho _{ + }   } { \varepsilon _{ i }   }\left(1+\frac { 1 } { 4r_{ 1 }  \varepsilon _{ i }   }\right).\label{eq70}\end{equation}

In Eq.~\eqref{eq49}, the function $\rho _{ f }$ varies from one to $\rho _{ f\max }  >2$, as given by Eq.~\eqref{eq47}. The threshold number of wave photons varies within the interval

\begin{equation}r_{ sh\left(\min \right) }  ^{ \left(0\right) }\le r_{ sh }  \left(\rho _{ + }  \right)\le r_{ sh\left(\max\right) }.\label{eq71}\end{equation}

Here, $r_{ sh\left(\min \right) }  ^{ \left(0\right) }$ is given by Eq.~\eqref{eq51} for zero pair opening angle, whereas $r_{ sh\left(\max\right) }$ is determined by

\begin{equation}r_{ sh\left(\max\right) }  =\left\lceil \frac { 2 } { \varepsilon _{ i }   }\left(1+\frac { 1 } { 4r_{ 1 }  \varepsilon _{ i }   }\right)\right\rceil .\label{eq72}\end{equation}

We determine the initial-electron energies for which the threshold number of wave photons absorbed at the second vertex starts from unity throughout the range of pair opening angles, or equivalently of $\rho _{ + }$. In this case, $r_{ sh\left(\max\right) }  =1$ in Eq.~\eqref{eq72}. The initial-electron energy must therefore satisfy

\begin{equation}\varepsilon _{ i }  >\varepsilon _{ * }  =1+\sqrt[] { 1+\frac { 1 } { 2r_{ 1 }   } }, \quad \left(r_{ 1 }  \ge 1,~r_{ 2 }  \ge 1\right).\label{eq73}\end{equation}

For $r_{ 1 }  =1$, we have $\varepsilon _{ * }  \approx 2.225$. Note that $\varepsilon _{ * }  >\varepsilon _{ * }  ^{ \left(0\right) }$, as follows from Eq.~\eqref{eq53}. As the initial-electron energy decreases, $\left(\varepsilon _{ i }   < \varepsilon _{ * }  \right)$, the threshold number $r_{ sh\left(\max\right) }$ increases rapidly. For $\varepsilon _{ i }   <  < 1$, the threshold number of absorbed photons becomes very large, $\left(r_{ sh\left(\max\right) }  \sim\varepsilon _{ i }  ^{ -2 }>>1\right)$. This increasing threshold characterizes multiphoton kinematics.

Equations \eqref{eq63} and \eqref{eq65} determine the Breit--Wheeler positron-energy interval over the entire allowed range of pair opening angles at a fixed intermediate gamma-quantum energy. For Breit--Wheeler positron energies above $\frac { \varepsilon _{ \gamma  }   } { 2 }$, we obtain

\begin{equation}\frac { \varepsilon _{ \gamma  }   } { 2 }\le \varepsilon _{ + }  \le \varepsilon _{ +\max }  \left(\varepsilon _{ f }  \right), \quad \varepsilon _{ +\max }  \left(\varepsilon _{ f }  \right)=\frac { \varepsilon _{ \gamma  }   } { 2 }\left(1+\gamma _{ f }  \right).\label{eq74}\end{equation}

For Breit--Wheeler positron energies below $\frac { \varepsilon _{ \gamma  }   } { 2 }$, we obtain

\begin{equation}\varepsilon _{ +\min  }  \left(\varepsilon _{ f }  \right)\le \varepsilon _{ + }  \le \frac { \varepsilon _{ \gamma  }   } { 2 }, \varepsilon _{ +\min  }  \left(\varepsilon _{ f }  \right)=\frac { \varepsilon _{ \gamma  }   } { 2 }\left(1-\gamma _{ f }  \right).\label{eq75}\end{equation}

Here, $\gamma _{ f }$ is defined by Eq.~\eqref{eq45}.

Comparing Eqs.~\eqref{eq74} and \eqref{eq75} shows that varying the pair opening angle continuously changes the Breit--Wheeler positron energy within the interval

\begin{equation}\frac { \varepsilon _{ \gamma  }   } { 2 }\left(1-\gamma _{ f }  \right)\le \varepsilon _{ + }  \le \frac { \varepsilon _{ \gamma  }   } { 2 }\left(1+\gamma _{ f }  \right).\label{eq76}\end{equation}

Using Eq.~\eqref{eq76}, we can express the angular dependence of the Breit--Wheeler positron and electron energies in terms of $\alpha _{ \pm  }$:

\begin{equation}\varepsilon _{ + }  =\frac { \varepsilon _{ \gamma  }   } { 2 }\left(1+\alpha _{ \pm  }  \gamma _{ f }  \right), \quad \varepsilon _{ - }  =\frac { \varepsilon _{ \gamma  }   } { 2 }\left(1-\alpha _{ \pm  }  \gamma _{ f }  \right).\label{eq77}\end{equation}

The parameter $\alpha _{ \pm  }$ varies within the interval

\begin{equation}-1\le \alpha _{ \pm  }  \le 1.\label{eq78}\end{equation}

Equations \eqref{eq63} and \eqref{eq77} readily give the relation between $\alpha _{ \pm  }$ and $\rho _{ + }$ at a fixed intermediate gamma-quantum energy:

\begin{equation}|\alpha _{ \pm  }  |=\sqrt[] { \frac { \left(1-\frac { \rho _{ + }   } { \varepsilon _{ \gamma  }  r_{ 2 }   }\right) } { \left(1-\frac { 1 } { \varepsilon _{ \gamma  }  r_{ 2 }   }\right) } }.\label{eq79}\end{equation}

Thus, for $\rho _{ + }  =1$ we have $\alpha _{ \pm  }  =\pm 1$, whereas for $\rho _{ + }  \to \varepsilon _{ \gamma  }  r_{ 2 }$ we have $|\alpha _{ \pm  }  |\to 0$.

Equations \eqref{eq63} and \eqref{eq65}--\eqref{eq73} completely determine the Breit--Wheeler positron (electron) energy as a function of the Compton-electron energy and the pair opening angle.

Using the above results, we plot the pair opening angle as a function of the Compton-electron and Breit--Wheeler positron energies. We consider $\varepsilon _{ i }  =0.15$ with $r_{ 1 }  =1$ and $r_{ 2 }  =\{r_{ sh\left(\min \right) }  ^{ \left(0\right) },r_{ sh\left(\max\right) }  ,100  \}$, as specified in Eqs.~\eqref{eq51} and \eqref{eq72}.

Figure 2 shows that, for $r_{ 2 }   < r_{ sh\left(\max\right) }$, the maximum opening angle corresponding to $\delta _{ \pm \max }  ^{ 2 }=r_{ 2 }  ^{ 2 }$ in Eq.~\eqref{eq55} is not reached. At low $r_{ 2 }$, the maximum angle lies closer to the minimum Compton-electron energy $\varepsilon _{ f\min }$ given by Eq.~\eqref{eq24}. For large $r_{ 2 }  \gg r_{ sh\left(\min \right) }  ^{ \left(0\right) }$, the maximum opening angle is attained on the curve defined by

\begin{equation}\delta _{ \pm  }  ^{ 2 }=r_{ 2 }  ^{ 2 }\Leftrightarrow \frac { \varepsilon _{ i }  -\varepsilon _{ f }   } { \varepsilon _{ + }  \left(\varepsilon _{ i }  -\varepsilon _{ f }  -\varepsilon _{ + }  \right) }=2r_{ 2 }.\label{eq80}\end{equation}

Equation \eqref{eq80} follows by substituting the maximum opening angle into Eq.~\eqref{eq43}. Solving Eq.~\eqref{eq80} for the Compton-electron energy gives

\begin{equation}\varepsilon _{ f }  =\frac { 2r_{ 2 }  \varepsilon _{ + }  \left(\varepsilon _{ i }  -\varepsilon _{ + }  \right)-\varepsilon _{ i }   } { 2r_{ 2 }  \varepsilon _{ + }  -1 }.\label{eq81}\end{equation}

\begin{figure*}[t]
\centering
\includegraphics[width=.48\textwidth]{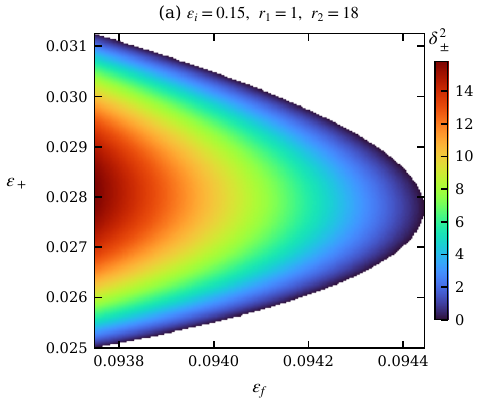}
\includegraphics[width=.48\textwidth]{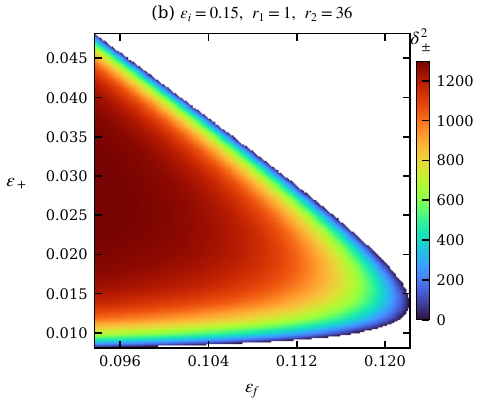}
\\[2pt]
\includegraphics[width=.48\textwidth]{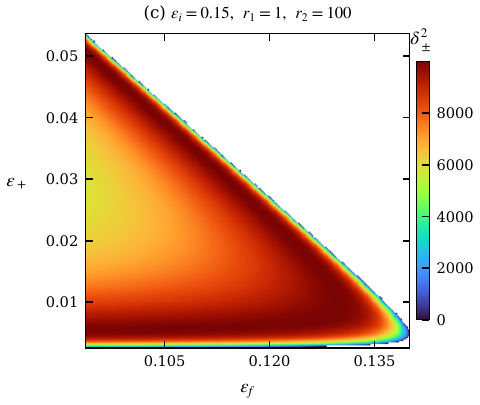}
\caption{Angular parameter $\delta _{ \pm  }  ^{ 2 }$ from Eq.~\eqref{eq43} as a function of the Compton-electron energy $\varepsilon _{ f }$ and the Breit--Wheeler positron energy $\varepsilon _{ + }$ for the initial-electron energy $\varepsilon _{ i }  =0.15$, $r_{ 1 }  =1$, and $r_{ 2 }  =\{r_{ sh\left(\min \right) }  ^{ \left(0\right) },r_{ sh\left(\max\right) }  ,100  \}$ specified in Eqs.~\eqref{eq51} and \eqref{eq72}.}
\label{fig2}
\end{figure*}

The curve \eqref{eq81} is clearly visible in Fig.~\ref{fig2}(c).

Increasing the number of photons absorbed at the second vertex thus substantially broadens the allowed final-particle energy region. For $\varepsilon _{ i }  =0.15$ and $r_{ 1 }  =1$, the minimum Compton-electron energy is $\varepsilon _{ f\min }  =0.09375$, and the maximum intermediate gamma-quantum energy is $\varepsilon _{ \gamma \max }  =0.05625$. For $r_{ 2 }  =18$, 36, and 100, the maximum Compton-electron energies are $0.09444$, $0.12222$, and $0.14000$, respectively. Immediately above the pair-production threshold, only a narrow Compton-energy interval is therefore allowed. Increasing $r_{ 2 }$ permits pair production at a lower intermediate gamma-quantum energy, thereby broadening this interval.

At each fixed $\varepsilon _{ f }$, the angular-parameter distribution is symmetric about $\varepsilon _{ + }  =\varepsilon _{ \gamma  }  /2$. This symmetry expresses the equivalence of the electron and positron at the second vertex.

For $r_{ 2 }  =18$, the maximum angular parameter is $\delta _{ \pm  }  ^{ 2 }\simeq 15.80$, attained at $\varepsilon _{ f }  =0.09375$ and $\varepsilon _{ + }  =\varepsilon _{ - }  =0.028125$. It is well below the limiting value $r_{ 2 }  ^{ 2 }=324$ because the intermediate gamma quantum does not have sufficient energy to reach that angle. For $r_{ 2 }  =36$ and 100, the maximum values $\delta _{ \pm  }  ^{ 2 }=1296$ and $10000$ are already attained on the curve \eqref{eq80}. Indeed, the existence condition $r_{ 2 }  \varepsilon _{ \gamma  }  \ge 2$ can be satisfied at $\varepsilon _{ \gamma \max }  =0.05625$ for these two harmonics. The boundaries of the colored regions therefore determine the allowed kinematics.

\section{Resonant process rate}

Under resonant conditions, the Compton and Breit--Wheeler electrons have different energy spectra and kinematics, as discussed in Sec.~III. We therefore consider the direct channel A without exchange interference or polarization correlations between the vertices \cite{ref64,ref65}. The contributions of these correlations and of the exchange channel to the full process are studied in ~\cite{ref49,ref50,ref51}.

The partial probability per unit time is

\begin{equation}\begin{gathered}dW_{ r_{ 1 }  r_{ 2 }   }  =\frac { 4\pi \alpha   ^{ 2 }m  ^{ 4 } } { \widetilde{E}_{ i }   }\frac { K_{ r_{ 1 }   }  P_{ r_{ 2 }   }   } { |q  ^{ 2 }|  ^{ 2 } }\times \\ \times \delta   ^{ \left(4\right) }\left(\widetilde{p}_{ f }  +\widetilde{p}_{ + }  +\widetilde{p}_{ - }  -\widetilde{p}_{ i }  -lk\right)\prod _{ j=f,+,- }  \frac { d  ^{ 3 }\widetilde{p}_{ j }   } { \widetilde{E}_{ j }   }.\end{gathered}\label{eq82}\end{equation}

Here, $l=r_{ 1 }  +r_{ 2 }$, $\alpha$ is the fine-structure constant, and the functions $K_{ r_{ 1 }   }$ and $P_{ r_{ 2 }   }$ are defined as follows \cite{ref11,ref18}:

\begin{equation}K_{ r_{ 1 }   }  =-4J_{ r_{ 1 }   }  ^{ 2 }\left(z_{ f }  \right)+\eta   ^{ 2 }\left(2+\frac { u_{ f }  ^{ 2 } } { 1+u_{ f }   }\right)B_{ r_{ 1 }   }  \left(z_{ f }  \right),\label{eq83}\end{equation}

\begin{equation}P_{ r_{ 2 }   }  =J_{ r_{ 2 }   }  ^{ 2 }\left(z_{ \pm  }  \right)+\eta   ^{ 2 }\left(u_{ \pm  }  -\frac { 1 } { 2 }\right)B_{ r_{ 2 }   }  \left(z_{ \pm  }  \right),\label{eq84}\end{equation}

\begin{equation}B_{ n }  \left(z\right)=J_{ n-1 }  ^{ 2 }\left(z\right)+J_{ n+1 }  ^{ 2 }\left(z\right)-2J_{ n }  ^{ 2 }\left(z\right),\label{eq85}\end{equation}

\begin{equation}\begin{gathered}z_{ f }  =\frac { 2r_{ 1 }  \eta  } { \sqrt[] { 1+\eta   ^{ 2 } } }\sqrt[] { \frac { u_{ f }   } { v_{ f }   }\left(1-\frac { u_{ f }   } { v_{ f }   }\right) }, \\ z_{ \pm  }  =\frac { 2r_{ 2 }  \eta  } { \sqrt[] { 1+\eta   ^{ 2 } } }\sqrt[] { \frac { u_{ \pm  }   } { v_{ \pm  }   }\left(1-\frac { u_{ \pm  }   } { v_{ \pm  }   }\right) },\end{gathered}\label{eq86}\end{equation}

\begin{equation}u_{ f }  =\frac { \left(kq\right) } { \left(kp_{ f }  \right) }\simeq \frac { \varepsilon _{ \gamma  }   } { \varepsilon _{ f }   }, \quad v_{ f }  =\frac { 2r_{ 1 }  \left(kp_{ i }  \right) } { m_{ * }  ^{ 2 } }\simeq 4r_{ 1 }  \varepsilon _{ i },\label{eq87}\end{equation}

\begin{equation}\begin{gathered}u_{ \pm  }  =\frac { \left(kq\right)  ^{ 2 } } { 4\left(kp_{ + }  \right)\left(kp_{ - }  \right) }\simeq \frac { \varepsilon _{ \gamma  }  ^{ 2 } } { 4\varepsilon _{ + }  \varepsilon _{ - }   }, \\ v_{ \pm  }  =\frac { r_{ 2 }  \left(kq\right) } { 2m_{ * }  ^{ 2 } }\simeq r_{ 2 }  \varepsilon _{ \gamma  }.\end{gathered}\label{eq88}\end{equation}

\subsection{Phase-space and resonant-profile integration}

We first integrate the spatial delta function in Eq.~\eqref{eq82} over the Breit--Wheeler electron momentum. We set $Q=q+r_{ 2 }  k$ and choose the positron polar axis along $Q$. Then $\widetilde{p}_{ - }  =Q-\widetilde{p}_{ + }$. At a fixed positron energy, the derivative of the electron energy with respect to $x=\cos \vartheta$ is $-\partial \widetilde{E}_{ - }  /\partial x=|Q||\widetilde{p}_{ + }  |/\widetilde{E}_{ - }$. Taking the reciprocal absolute value of the derivative of the energy-conserving delta-function argument, the angular integration gives $d\widetilde{E}_{ + }  d\varphi _{ * }  /|Q|$.

The energy factors of the pair particles thus cancel symmetrically. Under the ultrarelativistic conditions \eqref{eq7}--\eqref{eq14}, we use $|Q|\simeq E_{ \gamma  }$ and $\widetilde{E}_{ j }  \simeq E_{ j }$. Using Eq.~$d  ^{ 3 }p_{ f }  /E_{ f }  \simeq \left(E_{ f }  /2\right)dE_{ f }  d\theta _{ f }  ^{ 2 }d\varphi _{ f }$ and the integrations over the two azimuthal angles, which give $4\pi   ^{ 2 }$, we obtain

\begin{equation}\begin{gathered}\frac { dW_{ r_{ 1 }  r_{ 2 }   }   } { dE_{ f }   dE_{ + }   d\theta _{ f }  ^{ 2 } }=\frac { 8\pi   ^{ 3 }\alpha   ^{ 2 }m  ^{ 4 }E_{ f }   } { E_{ i }  E_{ \gamma  }   }\times \\ \times \frac { K_{ r_{ 1 }   }  P_{ r_{ 2 }   }   } { \left(q  ^{ 2 }\right)  ^{ 2 }+\left(m_{ * }  ^{ 2 }\varepsilon _{ i }  \varepsilon _{ f }  \Upsilon _{ \gamma  }  \right)  ^{ 2 } }.\end{gathered}\label{eq89}\end{equation}

The intermediate gamma-quantum propagator is regularized by the Breit--Wigner procedure using the total Breit--Wheeler pair-production probability per unit time for the intermediate gamma quantum \cite{ref23}. The resonant width $\Upsilon _{ \gamma  }$ is then given by

\begin{equation}\Upsilon _{ \gamma  }  =\frac { \alpha { \rm{ P } }\left(\eta ,\varepsilon _{ \gamma \max }  \right) } { 2\pi \left(1+\eta   ^{ 2 }\right)\varepsilon _{ i }  \varepsilon _{ f }   },\quad \varepsilon _{ \gamma \max }  \approx \varepsilon _{ i }.\label{eq90}\end{equation}

Here, the function ${ \rm{ P } }\left(\eta ,\varepsilon _{ \gamma \max }  \right)$ is a sum over all allowed channels:

\begin{equation}{ \rm{ P } }\left(\eta ,\varepsilon _{ \gamma \max }  \right)=\sum  \limits_{ k=\left\lceil \varepsilon _{ i }  ^{ -1 }\right\rceil }  { \int_{1}^{k\varepsilon _{ i }  } \frac { P_{ k }  \left(u\right) du } { u\sqrt[] { u\left(u-1\right) } } },\label{eq91}\end{equation}

\begin{equation}P_{ k }  \left(u\right)=J_{ k }  ^{ 2 }\left(z\right)+\eta   ^{ 2 }\left(u-\frac { 1 } { 2 }\right)B_{ k }  \left(z\right),\label{eq92}\end{equation}

\begin{equation}z=\frac { 2k\eta  } { \sqrt[] { 1+\eta   ^{ 2 } } }\sqrt[] { \frac { u } { k\varepsilon _{ i }   }\left(1-\frac { u } { k\varepsilon _{ i }   }\right) }.\label{eq93}\end{equation}

The resonant width $\Upsilon _{ \gamma  }$ is chosen to be the maximum possible for this process. We next integrate Eq.~\eqref{eq89} over the Compton-electron emission angle. Using the resonant condition \eqref{eq15} and the Compton-electron angular relation \eqref{eq20}, the squared intermediate gamma-quantum four-momentum can be written as $q  ^{ 2 }=4m_{ * }  ^{ 2 }\varepsilon _{ i }  \varepsilon _{ f }   \left(  \delta _{ f \left( { 0 } \right)}  ^{ 2 }-\delta _{ f }  ^{ 2 }  \right)$. Here, $\delta _{ f }  ^{ 2 }$ is the resonant emission angle, related to the Compton-electron energy by Eq.~\eqref{eq20}, while $\delta _{ f \left( { 0 } \right) }  ^{ 2 }$ is the freely varying electron emission angle. Integration over the physical angular region gives

\begin{equation}\begin{gathered}I_{ r_{ 1 }   }  =\int_{0}^{\infty } \frac { \delta _{ f \left( { 0 } \right) }  ^{ 2 } } { 16 \left( { \delta _{ f \left( { 0 }  \right) }  ^{ 2 }-\delta _{ f }  ^{ 2 } }  \right)  ^{ 2 }+\Upsilon _{ \gamma  }  ^{ 2 } } = \\ =\frac { 1 } { 4\Upsilon _{ \gamma  }   }\left[ \frac { \pi  } { 2 }+\arctan   \left( { \frac { 4\delta _{ f }  ^{ 2 } } { \Upsilon _{ \gamma  }   } }  \right) \right].\end{gathered}\label{eq94}\end{equation}

The upper integration limit has been extended to infinity because the integral converges rapidly. Substituting the resonant angle from Eq.~\eqref{eq20}, we express the same integral directly in terms of the Compton-electron energy and the width \eqref{eq90}:

\begin{equation}I_{ r_{ 1 }   }  =\frac { \pi  } { 4\Upsilon _{ \gamma  }   }C_{ r_{ 1 }   }  \left(\varepsilon _{ f }  \right),\label{eq95}\end{equation}

where we introduce the averaged resonant profile function

\begin{equation}C_{ r_{ 1 }   }  \left(\varepsilon _{ f }  \right)=\frac { 1 } { 2 }+\frac { 1 } { \pi  }\arctan X_{ r_{ 1 }   }  , \quad \frac { 1 } { 2 }\le C_{ r_{ 1 }   }  \le 1.\label{eq96}\end{equation}

Here, we define

\begin{equation}X_{ r_{ 1 }   }  =\frac { 8\pi \left(1+\eta   ^{ 2 }\right)\left(\varepsilon _{ i }  -\varepsilon _{ f }  \right) } { \alpha P\left(\eta ,\varepsilon _{ i }  \right) }\left[ r_{ 1 }  -\frac { \varepsilon _{ i }  -\varepsilon _{ f }   } { 4\varepsilon _{ i }  \varepsilon _{ f }   } \right].\label{eq97}\end{equation}

For $\delta _{ f }  ^{ 2 }>>\Upsilon _{ \gamma  }$, the function obeys $X_{ r_{ 1 }   }  \gg 1$, the arctangent tends to $\pi /2$, and $C_{ r_{ 1 }   }  \to 1$. For $\delta _{ f }  ^{ 2 } <  < \Upsilon _{ \gamma  }$, we obtain $C_{ r_{ 1 }   }  =1/2$.

Using Eqs.~\eqref{eq89} and \eqref{eq95} together with $dE_{ f }   dE_{ + }  =\omega _{ BW }  ^{ 2 }d\varepsilon _{ f }   d\varepsilon _{ + }$, we obtain the following distribution in the Compton-electron and Breit--Wheeler positron energies:

\begin{equation}\frac { dW_{ r_{ 1 }  r_{ 2 }   }   } { d\varepsilon _{ f }   d\varepsilon _{ + }   }=\frac { 16\pi   ^{ 5 }\alpha m  ^{ 2 } } { \omega _{ BW }  \varepsilon _{ i }  ^{ 2 }\varepsilon _{ \gamma  }   }\frac { K_{ r_{ 1 }   }  P_{ r_{ 2 }   }   } { P\left(\eta ,\varepsilon _{ i }  \right) }C_{ r_{ 1 }   }  \left(\varepsilon _{ f }  \right).\label{eq98}\end{equation}

\subsection{Differential final-particle energy distributions}

Dividing Eq.~\eqref{eq98} by the characteristic Breit--Wheeler energy gives the partial resonant rate distribution in the Compton-electron and Breit--Wheeler positron energies:

\begin{equation}R_{ r_{ 1 }  r_{ 2 }   }  \left(\varepsilon _{ f }  ,\varepsilon _{ + }  \right)=\frac { dW_{ r_{ 1 }  r_{ 2 }   }   } { \omega _{ BW }   d\varepsilon _{ f }   d\varepsilon _{ + }   }=D_{ \omega  }  \Psi _{ r_{ 1 }  r_{ 2 }   }  \left(\varepsilon _{ f }  ,\varepsilon _{ + }  \right).\label{eq99}\end{equation}

Here, we have separated a frequency factor that depends on the electromagnetic-wave frequency and the angle between the wave momentum and the initial-electron momentum:

\begin{equation}D_{ \omega  }  =16\pi   ^{ 5 }\alpha \left[\frac { \omega  } { m }\sin   ^{ 2 }\left(\frac { \theta _{ i }   } { 2 }\right)\right]  ^{ 2 }.\label{eq100}\end{equation}

\begin{figure}[t]\centering\includegraphics[width=\columnwidth]{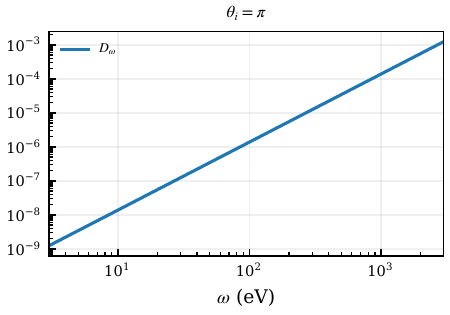}\caption{Frequency factor $D_{ \omega  }$ from Eq.~\eqref{eq100} as a function of the external-field frequency for $\theta _{ i }  =\pi$.}\label{fig3}\end{figure}

Figure \ref{fig3} shows the frequency factor $D_{ \omega  }$ as a function of the photon energy of the external wave. In a head-on collision, $\theta _{ i }  =\pi$, the geometrical factor is maximal. For $\omega =3$, 30, 300, and 3000 eV, we obtain $D_{ \omega  }  \simeq 1.23\times 10  ^{ -9 }$, $1.23\times 10  ^{ -7 }$, $1.23\times 10  ^{ -5 }$, and $1.23\times 10  ^{ -3 }$, respectively. A tenfold increase in frequency therefore increases this factor by a factor of one hundred. Away from the head-on geometry, $D_{ \omega  }$ decreases as $\sin   ^{ 4 }\left(\theta _{ i }  /2\right)$.

The functions $\Psi _{ r_{ 1 }  r_{ 2 }   }$ are the partial resonant electron-trident rate distributions in the final-particle energies.

\begin{equation}\Psi _{ r_{ 1 }  r_{ 2 }   }  \left(\varepsilon _{ f }  ,\varepsilon _{ + }  \right)= \frac { C_{ r_{ 1 }   }  \left(\varepsilon _{ f }  \right)K_{ r_{ 1 }   }  \left(u_{ f }  ,z_{ f }  \right)P_{ r_{ 2 }   }  \left(u_{ \pm  }  ,z_{ \pm  }  \right) } { \varepsilon _{ i }  ^{ 2 }\varepsilon _{ \gamma  }  \left(1+\eta   ^{ 2 }\right)  ^{ 2 }P\left(\eta ,\varepsilon _{ i }  \right) }.\label{eq101}\end{equation}

The arguments of $K_{ r_{ 1 }   }$ in Eq.~\eqref{eq83} and $P_{ r_{ 2 }   }$ in Eq.~\eqref{eq84} are expressed in terms of the energy variables \eqref{eq11} as follows:

\begin{equation}\begin{gathered}u_{ f }  =\frac { \varepsilon _{ \gamma  }   } { \varepsilon _{ f }   }, \quad v_{ f }  =4r_{ 1 }  \varepsilon _{ i }  , \\ u_{ \pm  }  =\frac { \varepsilon _{ \gamma  }  ^{ 2 } } { 4\varepsilon _{ + }  \varepsilon _{ - }   }, \quad v_{ \pm  }  =r_{ 2 }  \varepsilon _{ \gamma  },\end{gathered}\label{eq102}\end{equation}

\begin{equation}\varepsilon _{ f\min }  =\frac { \varepsilon _{ i }   } { 1+4r_{ 1 }  \varepsilon _{ i }   }, \quad \varepsilon _{ f\max }  =\varepsilon _{ i }  -\frac { 1 } { r_{ 2 }   },\label{eq103}\end{equation}

\begin{equation}\varepsilon _{ +\min ,\max }  =\frac { \varepsilon _{ \gamma  }   } { 2 }\left(1\mp \gamma _{ f }  \right), \quad \gamma _{ f }  =\sqrt[] { 1-\frac { 1 } { r_{ 2 }  \varepsilon _{ \gamma  }   } }.\label{eq104}\end{equation}

Using the symmetry of Eq.~\eqref{eq88} and of the limits \eqref{eq104}, we obtain

\begin{equation}
\begin{gathered}
    R_{ r_{ 1 }  r_{ 2 }   }  \left(\varepsilon _{ f }  ,\varepsilon _{ + }  \right)=\\=R_{ r_{ 1 }  r_{ 2 }   }  \left(\varepsilon _{ f }  ,\varepsilon _{ i }  -\varepsilon _{ f }  -\varepsilon _{ + }  \right)=R_{ r_{ 1 }  r_{ 2 }   }  \left(\varepsilon _{ f }  ,\varepsilon _{ - }  \right).
\end{gathered}
\label{eq105}\end{equation}

\begin{figure*}[t]\centering\includegraphics[width=.9\textwidth]{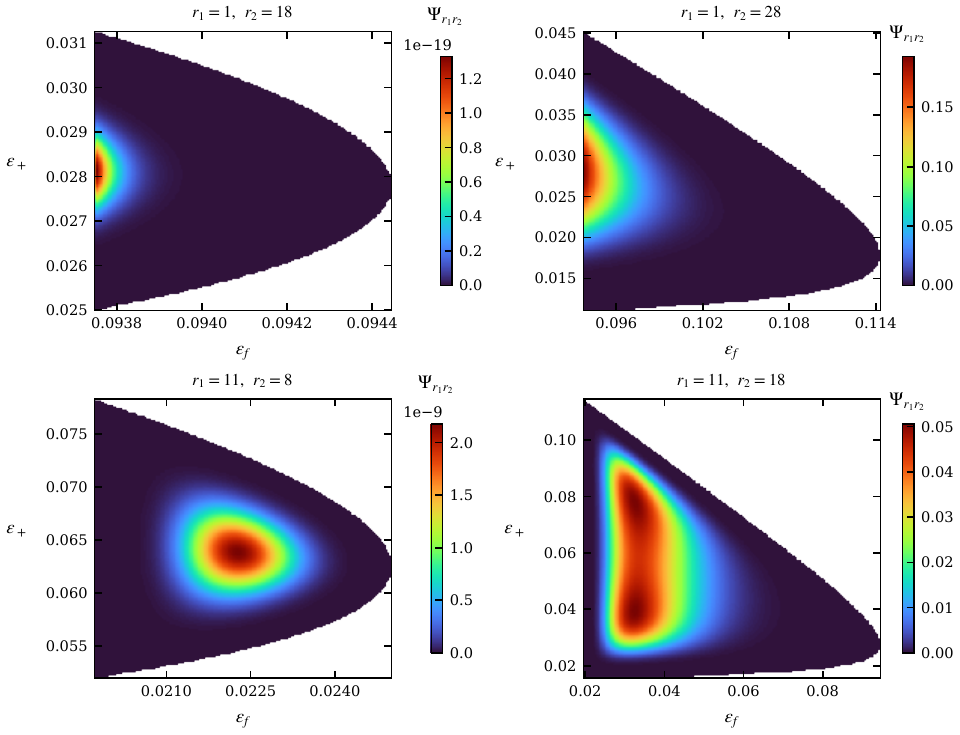}\caption{Partial distribution functions $\Psi _{ r_{ 1 }  r_{ 2 }   }$ from Eq.~\eqref{eq101} in the Compton-electron and Breit--Wheeler positron energies for $\varepsilon _{ i }  =0.15$, $\eta =1.2$, and harmonics $\left(r_{ 1 }  ,r_{ 2 }  \right)=\left(1,18\right),\left(1,28\right),\left(11,8\right),\left(11,18\right)$.}\label{fig4}\end{figure*}

Figure \ref{fig4} illustrates how the thresholds of the two elementary reactions shape the joint final-particle energy distribution. For $\left(r_{ 1 }  ,r_{ 2 }  \right)=\left(1,18\right)$, the Compton-electron energy is $0.09375\le \varepsilon _{ f }  \le 0.09444$. The intermediate gamma quantum therefore receives energy only within a narrow interval around $0.056$. The Breit--Wheeler process is then just above threshold, $r_{ 2 }  \varepsilon _{ \gamma  }  =1$. The two pair particles have nearly equal energies, the available phase space is small, and the high-harmonic Bessel function further suppresses the probability. Consequently, the maximum $\Psi _{ 1,18 }  \simeq 1.33\times 10  ^{ -19 }$ is attained at $\left(\varepsilon _{ f }  ,\varepsilon _{ + }  \right)\simeq \left(0.093754,0.028123\right)$. For $r_{ 2 }  =28$, pair production occurs farther above threshold, and the maximum increases to $0.193$ at $\left(0.093789,0.028105\right)$. The approximately eighteen-order-of-magnitude difference between these partial channels thus reflects threshold pair-production dynamics for the same initial state.

For $r_{ 1 }  =11$, the electron at the first vertex can transfer a larger fraction of its initial energy to the gamma quantum. For $r_{ 2 }  =8$, the maximum is $2.18\times 10  ^{ -9 }$ at $\left(\varepsilon _{ f }  ,\varepsilon _{ + }  \right)\simeq \left(0.02227,0.06386\right)$, whereas for $r_{ 2 }  =18$ it is $0.0505$ at $\left(0.03268,0.03961\right)$. In the latter case, another maximum occurs at $\varepsilon _{ + }  \simeq 0.07772$: the two positron energies sum to the intermediate gamma-quantum energy at fixed $\varepsilon _{ f }$. This mirror symmetry expresses the equivalence of the electron and positron at the second vertex, Eq.~\eqref{eq105}. The Compton electron has no such symmetry. Its energy is determined at the first vertex, while the proximity of the maxima to its lower energy boundary results from competition between the Compton matrix element, the pair-production probability, and the averaged resonant profile function.

Summing Eq.~\eqref{eq99} over all partial rates gives the total rate distribution in the final-particle energies:

\begin{equation}\begin{gathered}R\left(\varepsilon _{ f }  ,\varepsilon _{ + }  \right)=D_{ \omega  }  \Psi \left(\varepsilon _{ f }  ,\varepsilon _{ + }  \right), \\ \Psi =\sum _{ r_{ 1 }  =1 }  ^{ \infty  }\sum _{ r_{ 2 }  =r_{ { \rm{ s } }{ \rm{ h } }\left({ \rm{ m } }{ \rm{ i } }{ \rm{ n } }\right) }   }  ^{ \infty  }\Psi _{ r_{ 1 }  r_{ 2 }   }  .\end{gathered}\label{eq106}\end{equation}

\begin{figure}[t]\centering\includegraphics[width=\columnwidth]{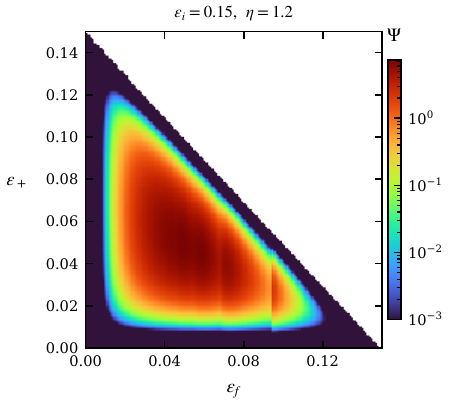}\caption{Total distribution function $\Psi$ from Eq.~\eqref{eq106} in the Compton-electron and Breit--Wheeler positron energies for $\varepsilon _{ i }  =0.15$ and $\eta =1.2$.}\label{fig5}\end{figure}

The total distribution \eqref{eq106} combines the allowed harmonics at both vertices; see Fig.~\ref{fig5}. For $\varepsilon _{ i }  =0.15$ and $\eta =1.2$, we obtain $\Psi _{ \max }  \simeq 7.41$ at $\left(\varepsilon _{ f }  ,\varepsilon _{ + }  \right)\simeq \left(0.0494,0.0504\right)$. The gamma quantum therefore carries approximately two-thirds of the initial energy and subsequently transfers nearly equal energies to the electron and positron of the pair. The interior region of enhanced probability arises because pair production requires a sufficiently energetic gamma quantum, while its emission must not lie in the suppressed hard end of the Compton spectrum. As $\varepsilon _{ f }  \to \varepsilon _{ i }$, the gamma-quantum energy decreases and the Breit--Wheeler contribution falls sharply. Lowering the energy of either pair particle increases the required number of absorbed wave photons. The density is therefore suppressed near the boundaries of the kinematic triangle; its interior structure is determined by the dynamics of both vertices, rather than by energy conservation alone.

\subsection{Compton-electron spectrum}

Integrating Eq.~\eqref{eq99} over the Breit--Wheeler positron energy at a fixed Compton-electron energy gives

\begin{equation}M_{ r_{ 1 }  r_{ 2 }   }  \left(\varepsilon _{ f }  \right)=\int _{ \varepsilon _{ +\min  }   }  ^{ \varepsilon _{ +\max }   }R_{ r_{ 1 }  r_{ 2 }   }  \left(\varepsilon _{ f }  ,\varepsilon _{ + }  \right) d\varepsilon _{ + }  .\label{eq107}\end{equation}

For this integration, we can change variables to the invariant $u=u_{ \pm  }$. Accounting for both positron-energy branches, we obtain

\begin{equation}
\begin{gathered}
    \varepsilon _{ + }  =\frac { \varepsilon _{ \gamma  }   } { 2 }\left(1\pm \sqrt[] { 1-\frac { 1 } { u } }\right), \\
    \sum _{ \pm  }  |d\varepsilon _{ + }  |=\frac { \varepsilon _{ \gamma  }   du } { 2u\sqrt[] { u\left(u-1\right) } }.
\end{gathered}
\label{eq108}\end{equation}

Equations \eqref{eq91} and \eqref{eq108} immediately give

\begin{equation}\int _{ \varepsilon _{ +\min  }   }  ^{ \varepsilon _{ +\max }   }P_{ r_{ 2 }   }  \left(u_{ \pm  }  ,z_{ \pm  }  \right) d\varepsilon _{ + }  =\frac { \varepsilon _{ \gamma  }   } { 2 } { \rm{ P } }_{ r_{ 2 }   }  \left(\eta ,\varepsilon _{ \gamma  }  \right).\label{eq109}\end{equation}

Using Eq.~\eqref{eq109}, Eq.~\eqref{eq107} becomes

\begin{equation}\begin{gathered}M_{ r_{ 1 }  r_{ 2 }   }  =D_{ \omega  }  \Phi _{ r_{ 1 }  r_{ 2 }   }  , \\ \Phi _{ r_{ 1 }  r_{ 2 }   }  \left(\varepsilon _{ f }  \right)=\frac { C_{ r_{ 1 }   }  \left(\varepsilon _{ f }  \right)K_{ r_{ 1 }   }  \left(u_{ f }  ,z_{ f }  \right) } { 2\varepsilon _{ i }  ^{ 2 }\left(1+\eta   ^{ 2 }\right)  ^{ 2 } }\frac { P_{ r_{ 2 }   }  \left(\eta ,\varepsilon _{ \gamma  }  \right) } { P\left(\eta ,\varepsilon _{ i }  \right) }.\end{gathered}\label{eq110}\end{equation}

\begin{figure*}[t]\centering\includegraphics[width=.9\textwidth]{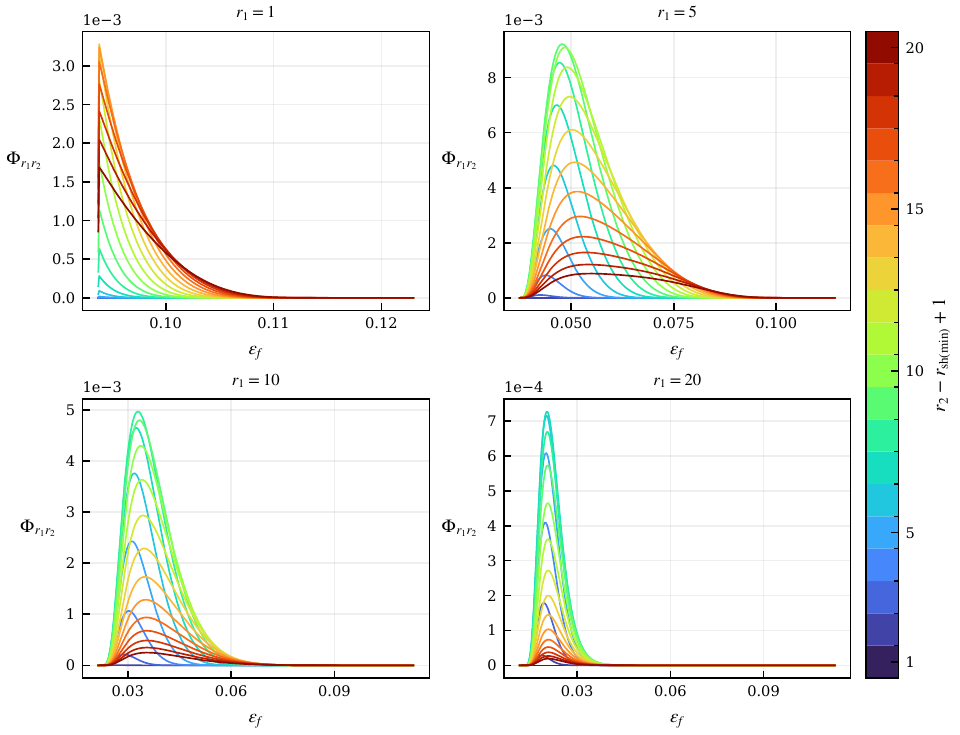}\caption{Partial Compton distributions $\Phi _{ r_{ 1 }  r_{ 2 }   }$ from Eq.~\eqref{eq110} for $r_{ 1 }  =1,5,10,20;\varepsilon _{ i }  =0.15,\eta =1.2$. The colors indicate twenty consecutive values of $r_{ 2 }$ starting at threshold.}\label{fig6}\end{figure*}

The partial spectra in Fig.~\ref{fig6} show which part of the joint distribution remains after integration over the pair-particle energies. Each curve corresponds to definite numbers of wave photons absorbed at the first and second vertices. Summing Eq.~\eqref{eq110} over all pair-production channels gives ${ \rm{ P } }\left(\eta ,\varepsilon _{ \gamma  }  \right)$ in the numerator, while the width retains ${ \rm{ P } }\left(\eta ,\varepsilon _{ i }  \right)$. Thus, even after integration, the Compton spectrum of the trident process retains its dependence on the second vertex:

\begin{equation}\begin{gathered}M\left(\varepsilon _{ f }  \right)=D_{ \omega  }  \Phi \left(\varepsilon _{ f }  \right), \\ \Phi =\frac { P\left(\eta ,\varepsilon _{ \gamma  }  \right) } { 2\varepsilon _{ i }  ^{ 2 }\left(1+\eta   ^{ 2 }\right)  ^{ 2 }P\left(\eta ,\varepsilon _{ i }  \right) }\times \\ \times \sum _{ r_{ 1 }  =1 }  ^{ \infty  }C_{ r_{ 1 }   }  \left(\varepsilon _{ f }  \right)K_{ r_{ 1 }   }  \left(u_{ f }  ,z_{ f }  \right).\end{gathered}\label{eq111}\end{equation}

The ratio ${ \rm{ P } }\left(\eta ,\varepsilon _{ \gamma  }  \right)/{ \rm{ P } }\left(\eta ,\varepsilon _{ i }  \right)$ in Eq.~\eqref{eq111} gives the energy-dependent pair-production weight at a specified initial energy. It is small when the Compton electron leaves insufficient energy for the intermediate gamma quantum. The averaged resonant profile function $C_{ r_{ 1 }   }$ additionally accounts for the fraction of the broadened pole that lies within the physical angular region. The Compton electron in a pair-production event is therefore selected by the conditions at both vertices.

For $r_{ 1 }  =1$, 5, 10, and 20, the largest partial values in Fig.~\ref{fig6} are $3.28\times 10  ^{ -3 }$, $9.21\times 10  ^{ -3 }$, $4.97\times 10  ^{ -3 }$, and $7.27\times 10  ^{ -4 }$ at $\varepsilon _{ f }  \simeq 0.09383$, $0.04777$, $0.03290$, and $0.02030$, respectively. The most important pair-production harmonic orders are 31, 17, 15, and 14. Going from the first to the fifth Compton harmonic increases the available gamma-quantum energy and reduces the number of photons required at the second vertex to produce a pair. This raises the maximum. Further increasing $r_{ 1 }$ shifts the maximum toward lower Compton-electron energies, but suppression of the high Compton harmonic reduces its height. The dominant contribution therefore reflects a balance between kinematic access to pair production and the probability of emitting a sufficiently hard gamma quantum.

The lower Compton boundary has a distinct physical meaning. At this boundary, the electron scattering angle vanishes, as does the argument of the first-vertex Bessel functions. For $r_{ 1 }  >1$, the corresponding spectrum therefore starts from zero, whereas the first harmonic can have a finite boundary contribution. The averaged resonant profile function equals one-half at this boundary because the physical angular region contains only half of the symmetric resonant profile. This explains the characteristic first-harmonic edge without a divergence.

\begin{figure}[t]\centering\includegraphics[width=\columnwidth]{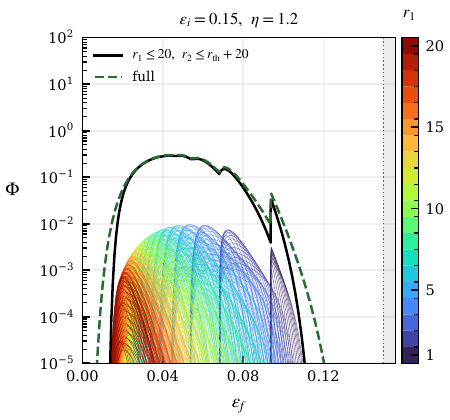}\caption{Compton distribution \eqref{eq111}: the black curve is the sum $r_{ 1 }  \le 20,~r_{ 2 }  \le r_{ { \rm{ t } }{ \rm{ h } } }  +20$; the green dashed curve labeled full is the fully converged sum; the colored curves are partial contributions. $\varepsilon _{ i }  =0.15$, $\eta =1.2$.}\label{fig7}\end{figure}

In Fig.~\ref{fig7}, the total Compton distribution \eqref{eq111} has a maximum $\Phi \simeq 0.300$ at $\varepsilon _{ f }  \simeq 0.0431$. The Compton electron carries approximately $29\%$ of the initial energy, with the remainder transferred to the pair through the intermediate gamma quantum. The truncated and full sums are close over the main spectral region, but high harmonics are important for the precise shape of the edges. At $\varepsilon _{ f }  =0.050$, $0.09375$, and $0.120$, the full function is approximately $0.296$, $0.0284$, and $1.17\times 10  ^{ -5 }$, respectively. The decrease on the right results from suppressed pair production as the gamma-quantum energy decreases. On the left, increasingly hard Compton emission and higher first-vertex harmonics are required. The most probable energies therefore lie in the interior, rather than at the limit where all available energy is transferred to a single final particle.

We compare the full spectrum \eqref{eq111} with the single-vertex nonlinear Compton effect \cite{ref18,ref56}:

\begin{equation}\begin{gathered}\frac { dW_{ { \rm{ N } }{ \rm{ C } }{ \rm{ E } } }   } { dE_{ f }   }=\frac { \alpha m  ^{ 2 } } { 4\pi E_{ i }  ^{ 2 } }\sum _{ r_{ 1 }   }  K_{ r_{ 1 }   }  \left(u_{ f }  ,z_{ f }  \right), \\ u_{ f }  =\frac { E_{ i }  -E_{ f }   } { E_{ f }   }, \quad u_{ f }  \le 4r_{ 1 }  \varepsilon _{ i }  .\end{gathered}\label{eq112}\end{equation}

Since $E_{ i }  =\varepsilon _{ i }  \omega _{ BW }$, Eqs.~\eqref{eq100} and \eqref{eq111} give

\begin{equation}\begin{gathered}M=\frac { 8\pi   ^{ 5 }\alpha m  ^{ 2 } } { E_{ i }  ^{ 2 } }\frac { P\left(\eta ,\varepsilon _{ \gamma  }  \right) } { P\left(\eta ,\varepsilon _{ i }  \right) }\sum _{ r_{ 1 }   }  C_{ r_{ 1 }   }  K_{ r_{ 1 }   }  , \\ \frac { M } { dW_{ { \rm{ N } }{ \rm{ C } }{ \rm{ E } } }  /dE_{ f }   }=32\pi   ^{ 6 }\frac { P\left(\eta ,\varepsilon _{ \gamma  }  \right) } { P\left(\eta ,\varepsilon _{ i }  \right) }\times \\ \times \frac { \sum _{ r_{ 1 }   }  C_{ r_{ 1 }   }  K_{ r_{ 1 }   }   } { \sum _{ r_{ 1 }   }  K_{ r_{ 1 }   }   }.\end{gathered}\label{eq113}\end{equation}

In Eq.~\eqref{eq113}, the factor involving $C_{ r_{ 1 }   }$ lies between one-half and unity and characterizes the angular selection of the resonant state. The other factor, ${ \rm{ P } }\left(\eta ,\varepsilon _{ \gamma  }  \right)/{ \rm{ P } }\left(\eta ,\varepsilon _{ i }  \right)$, describes the conversion of the gamma quantum into a pair. These mechanisms act differently: the former changes the weights of the Compton harmonics near the angular boundary, while the latter suppresses events with a soft intermediate gamma quantum.

\begin{figure}[t]\centering\includegraphics[width=\columnwidth]{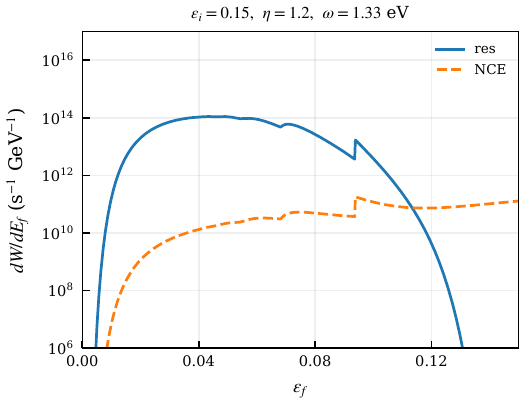}\caption{Full Compton distribution of the resonant trident process, Eq.~\eqref{eq111}, and the single-vertex Compton distribution, Eq.~\eqref{eq112}, with the normalizations used in these equations. Both ordinates are expressed in $s  ^{ -1 }{ \rm{ G } }{ \rm{ e } }{ \rm{ V } }  ^{ -1 }$; $\varepsilon _{ i }  =0.15$, $\eta =1.2$, and $\omega =1.33$ eV.}\label{fig8}\end{figure}

Figure \ref{fig8} compares distributions in the same Compton-electron energy, expressed in $s  ^{ -1 }{ \rm{ G } }{ \rm{ e } }{ \rm{ V } }  ^{ -1 }$. For $\omega =1.33$ eV, $\varepsilon _{ i }  =0.15$, $\eta =1.2$, and a head-on geometry, we obtain $\omega _{ BW }  =479.05$ GeV and $E_{ i }  =71.86$ GeV. The resonant spectrum peaks at $\varepsilon _{ f }  \simeq 0.0431$ with a value of $1.10\times 10  ^{ 14 }~s  ^{ -1 }{ \rm{ G } }{ \rm{ e } }{ \rm{ V } }  ^{ -1 }$. The single-vertex rate at the same energy is $1.58\times 10  ^{ 10 }~s  ^{ -1 }{ \rm{ G } }{ \rm{ e } }{ \rm{ V } }  ^{ -1 }$, giving a ratio of approximately $6.98\times 10  ^{ 3 }$. The difference in shape is particularly evident on the right: the single-vertex Compton effect permits the emission of a soft gamma quantum, whereas in the trident process this gamma quantum must also produce a pair. The resonant spectrum therefore decreases rapidly and crosses the single-vertex curve at $\varepsilon _{ f }  \simeq 0.113$. Since two different final states are being compared, this ratio characterizes these particular distributions and their normalizations.

\subsection{Breit-Wheeler-positron spectrum}

The positron-energy interval is widest at the maximum intermediate gamma-quantum energy. It can be written as

\begin{equation}\varepsilon _{ + }  =\frac { \varepsilon _{ \gamma \max }   } { 2 }\left(1+\alpha _{ \pm  }  \gamma _{ f\max }  \right), \quad -1\le \alpha _{ \pm  }  \le 1,\label{eq114}\end{equation}

\begin{equation}\varepsilon _{ \gamma \max }  =\varepsilon _{ i }  -\varepsilon _{ f\min }  , \quad\gamma _{ f\max }  =\sqrt[] { 1-\frac { 1 } { r_{ 2 }  \varepsilon _{ \gamma \max }   } }.\label{eq115}\end{equation}

At the minimum intermediate gamma-quantum energy, the interval contracts to equal pair-particle energies:

\begin{equation}\varepsilon _{ + }  =\varepsilon _{ - }  =\frac { 1 } { 2r_{ 2 }   }, \left(\varepsilon _{ f }  =\varepsilon _{ f\max }  \right).\label{eq116}\end{equation}

We fix the positron energy and integrate Eq.~\eqref{eq99} over the Compton-electron energy:

\begin{equation}\begin{gathered}\bar{M}_{ r_{ 1 }  r_{ 2 }   }  \left(\varepsilon _{ + }  \right)=D_{ \omega  }  \bar{\Phi }_{ r_{ 1 }  r_{ 2 }   }  \left(\varepsilon _{ + }  \right), \\ \bar{\Phi }_{ r_{ 1 }  r_{ 2 }   }  =\int _{ \varepsilon _{ f\min }   }  ^{ \bar{\varepsilon }_{ f }  \left(\varepsilon _{ + }  \right) }\Psi _{ r_{ 1 }  r_{ 2 }   }  \left(\varepsilon _{ f }  ,\varepsilon _{ + }  \right) d\varepsilon _{ f }  .\end{gathered}\label{eq117}\end{equation}

The upper limit is determined by the condition $4r_{ 2 }  \varepsilon _{ + }  \varepsilon _{ - }  \ge \varepsilon _{ \gamma  }$:

\begin{equation}\bar{\varepsilon }_{ f }  \left(\varepsilon _{ + }  \right)=\varepsilon _{ i }  -\frac { \varepsilon _{ + }   } { 1-\left(4r_{ 2 }  \varepsilon _{ + }  \right)  ^{ -1 } }, 4r_{ 2 }  \varepsilon _{ + }  >1,\label{eq118}\end{equation}

\begin{equation}\varepsilon _{ f\min }  \le \bar{\varepsilon }_{ f }  \left(\varepsilon _{ + }  \right)\le \varepsilon _{ f\max }.\label{eq119}\end{equation}

To evaluate the integral, we introduce the parametrization

\begin{equation}\varepsilon _{ f }  \left(\bar{\tau }\right)=\varepsilon _{ f\min }  +\bar{\Omega }_{ r_{ 1 }  r_{ 2 }   }  \left(\varepsilon _{ + }  \right)\bar{\tau }, \quad 0\le \bar{\tau }\le 1,\label{eq120}\end{equation}

\begin{equation}\bar{\Omega }_{ r_{ 1 }  r_{ 2 }   }  \left(\varepsilon _{ + }  \right)=\bar{\varepsilon }_{ f }  \left(\varepsilon _{ + }  \right)-\varepsilon _{ f\min }.\label{eq121}\end{equation}

We then obtain the following partial distribution function of the resonant trident process in the Breit--Wheeler positron energy:

\begin{equation}\bar{\Phi }_{ r_{ 1 }  r_{ 2 }   }  \left(\varepsilon _{ + }  \right)=\bar{\Omega }_{ r_{ 1 }  r_{ 2 }   }  \int _{ 0 }  ^{ 1 }\Psi _{ r_{ 1 }  r_{ 2 }   }  \left(\varepsilon _{ f }  \left(\bar{\tau }\right),\varepsilon _{ + }  \right) d\bar{\tau }.\label{eq122}\end{equation}

\begin{figure*}[t]\centering\includegraphics[width=.9\textwidth]{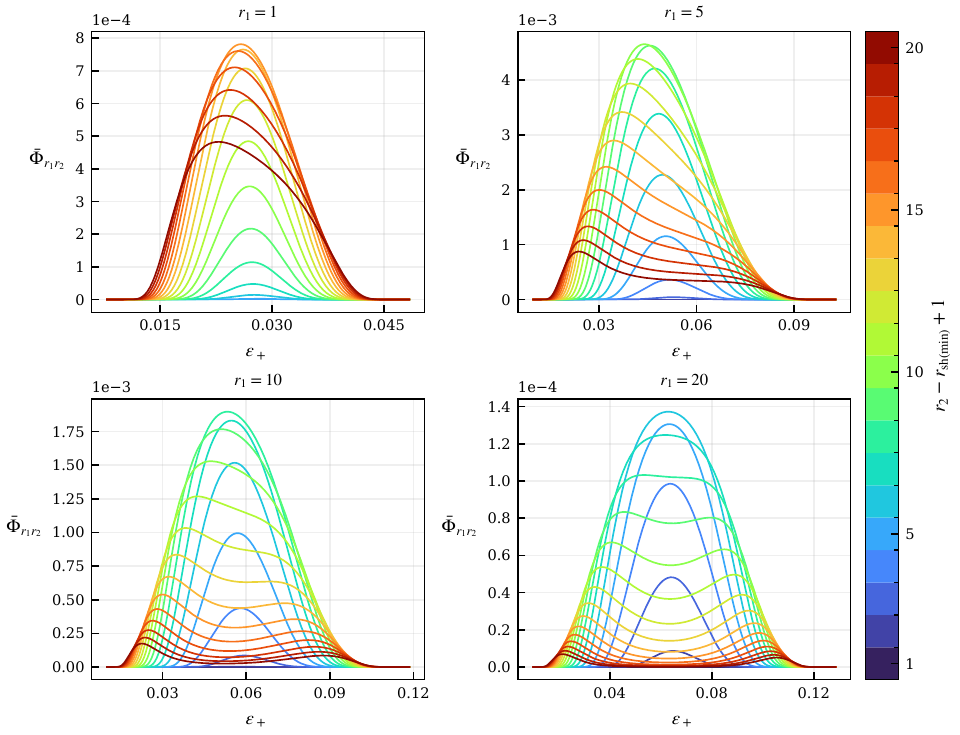}\caption{Partial distribution functions $\bar{\Phi }_{ r_{ 1 }  r_{ 2 }   }  \left(\varepsilon _{ + }  \right)$ from Eq.~\eqref{eq122} in the Breit--Wheeler positron energy for $r_{ 1 }  =1,5,10,20;\varepsilon _{ i }  =0.15,\eta =1.2$. The colors indicate twenty consecutive values of $r_{ 2 }$ starting at threshold.}\label{fig9}\end{figure*}

These partial spectra are shown in Fig.~\ref{fig9}. Summing over all wave-photon absorption processes gives

\begin{equation}\begin{gathered}\bar{M}\left(\varepsilon _{ + }  \right)=D_{ \omega  }  \bar{\Phi }\left(\varepsilon _{ + }  \right), \\ \bar{\Phi }=\sum _{ r_{ 1 }  =1 }  ^{ \infty  }\sum _{ r_{ 2 }  =r_{ { \rm{ s } }{ \rm{ h } }\left({ \rm{ m } }{ \rm{ i } }{ \rm{ n } }\right) }   }  ^{ \infty  }\bar{\Phi }_{ r_{ 1 }  r_{ 2 }   }  .\end{gathered}\label{eq123}\end{equation}

Here, $\bar{\Phi }$ is the total distribution function of the resonant electron trident process in the Breit--Wheeler positron energy. By Eq.~\eqref{eq105}, the same expressions \eqref{eq117}--\eqref{eq123} apply to the Breit--Wheeler electron upon replacing the energy $\varepsilon _{ + }$ by $\varepsilon _{ - }$.

In Fig.~\ref{fig9}, increasing $r_{ 1 }$ from 1 to 5 shifts the positron-distribution maximum from $\varepsilon _{ + }  \simeq 0.0258$ to $0.0440$ and increases its height from $7.82\times 10  ^{ -4 }$ to $4.65\times 10  ^{ -3 }$. The gamma quantum emitted at the first vertex receives more energy and can transfer more energy to each pair particle. For $r_{ 1 }  =10$ and 20, the maxima shift to $0.0533$ and $0.0628$, but decrease to $1.90\times 10  ^{ -3 }$ and $1.37\times 10  ^{ -4 }$. The limiting factor is now the probability of the high Compton harmonic. The dominant second-vertex harmonic orders are 32, 18, 15, and 13. Integration over the Compton-electron energy combines different gamma-quantum energies, so the positron-spectrum maximum need not correspond to equal sharing of a single fixed energy.

\begin{figure}[t]\centering\includegraphics[width=\columnwidth]{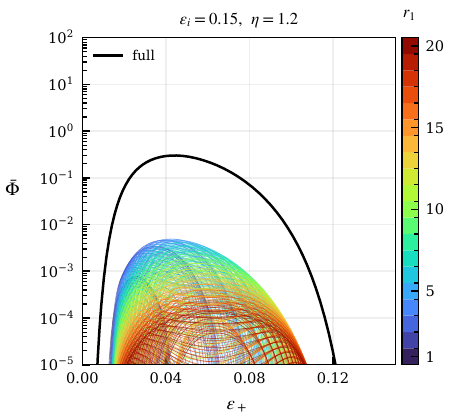}\caption{The black curve is the full positron-energy rate distribution of resonant electron trident pair production, Eq.~\eqref{eq123}, for $\varepsilon _{ i }  =0.15$ and $\eta =1.2$. The colored curves are partial contributions for different $r_{ 1 }$.}\label{fig10}\end{figure}

The full spectrum in Fig.~\ref{fig10} has a maximum $\bar{\Phi }\simeq 0.301$ at $\varepsilon _{ + }  \simeq 0.0441$, corresponding to a positron carrying approximately $29\%$ of the initial energy. A soft positron requires strongly asymmetric sharing of the gamma-quantum energy. A hard positron requires both hard Compton emission and the transfer of almost the entire gamma-quantum energy to a single particle. Both limits are suppressed. A broad maximum formed by many harmonics lies between them. For identical selection conditions, the pair electron has exactly the same integrated distribution, Eq.~\eqref{eq105}, whereas the Compton electron has a different spectrum.

\subsection{Total process rate}

Integrating Eq.~\eqref{eq110} over the Compton-electron energy gives the total partial rate of the resonant electron trident process:

\begin{equation}H_{ r_{ 1 }  r_{ 2 }   }  =\frac { W_{ r_{ 1 }  r_{ 2 }   }   } { \omega _{ BW }   }=D_{ \omega  }  Z_{ r_{ 1 }  r_{ 2 }   }  \left(\varepsilon _{ i }  ,\eta \right),\label{eq124}\end{equation}

\begin{equation}Z_{ r_{ 1 }  r_{ 2 }   }  =\int _{ \varepsilon _{ f\min }   }  ^{ \varepsilon _{ i }  -1/r_{ 2 }   }\Phi _{ r_{ 1 }  r_{ 2 }   }  \left(\varepsilon _{ f }  \right) d\varepsilon _{ f }.\label{eq125}\end{equation}

Integrating Eq.~\eqref{eq125} over the Compton-electron energy and summing over the allowed harmonics at both vertices gives the total resonant rate:

\begin{equation}\begin{gathered}H\left(\varepsilon _{ i }  ,\eta ,\omega \right)=\frac { W } { \omega _{ BW }   }=D_{ \omega  }  Z\left(\varepsilon _{ i }  ,\eta \right), \\ Z=\sum _{ r_{ 1 }  =1 }  ^{ \infty  }\sum _{ r_{ 2 }  =r_{ { \rm{ s } }{ \rm{ h } }\left({ \rm{ m } }{ \rm{ i } }{ \rm{ n } }\right) }   }  ^{ \infty  }Z_{ r_{ 1 }  r_{ 2 }   }  .\end{gathered}\label{eq126}\end{equation}

After summing over all second-vertex channels, Eqs.~\eqref{eq111} and \eqref{eq126} give

\begin{equation}\begin{gathered}Z=\frac { 1 } { 2\varepsilon _{ i }  ^{ 2 }\left(1+\eta   ^{ 2 }\right)  ^{ 2 } } \sum _{ r_{ 1 }  =1 }  ^{ \infty  }\int _{ \varepsilon _{ i }  /\left(1+4r_{ 1 }  \varepsilon _{ i }  \right) }  ^{ \varepsilon _{ i }   }  \times \\ \times \frac { P\left(\eta ,\varepsilon _{ \gamma  }  \right) } { P\left(\eta ,\varepsilon _{ i }  \right) }C_{ r_{ 1 }   }  \left(\varepsilon _{ f }  \right)K_{ r_{ 1 }   }  \left(u_{ f }  ,z_{ f }  \right) d\varepsilon _{ f }  .\end{gathered}\label{eq127}\end{equation}

Changing variables to $y=u_{ f }  /\left(4r_{ 1 }  \varepsilon _{ i }  \right)$ gives a form convenient for numerical evaluation:

\begin{equation}\begin{gathered}Z=\frac { 2 } { \left(1+\eta   ^{ 2 }\right)  ^{ 2 } }\sum _{ r_{ 1 }  =1 }  ^{ \infty  }r_{ 1 }  \int _{ 0 }  ^{ 1 }\frac { P\left(\eta ,\varepsilon _{ i }  -\varepsilon _{ f }  \left(y\right)\right) } { P\left(\eta ,\varepsilon _{ i }  \right) }\times \\ \times\frac { C_{ r_{ 1 }   }  \left(\varepsilon _{ f }  \left(y\right)\right)K_{ r_{ 1 }   }  \left(4r_{ 1 }  \varepsilon _{ i }  y,z_{ f }  \left(y\right)\right) } { \left(1+4r_{ 1 }  \varepsilon _{ i }  y\right)  ^{ 2 } } dy.\end{gathered}\label{eq128}\end{equation}

Here, $Z$ describes the dependence of the total resonant electron-trident rate on the initial-electron energy $\varepsilon _{ i }$ and field intensity $\eta$, while $Z_{ r_{ 1 }  r_{ 2 }   }$ is the corresponding partial distribution function.

\begin{figure}[t]\centering\includegraphics[width=\columnwidth]{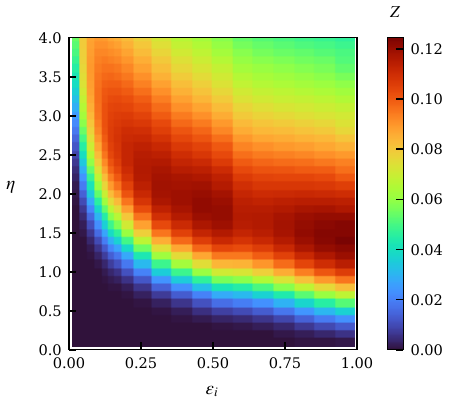}\caption{Total-rate distribution function $Z$ from Eq.~\eqref{eq128} versus the initial-electron energy $\varepsilon _{ i }$ and field intensity $\eta$.}\label{fig11}\end{figure}

In Fig.~\ref{fig11}, the function $Z$ characterizes the total process weight after integration over the final-particle energies. Its largest value in the displayed region, $Z\simeq 0.1245$, occurs near $\varepsilon _{ i }  =0.955$ and $\eta =1.4$. At low initial energies, pair production requires high harmonics and is suppressed. Increasing $\varepsilon _{ i }$ makes the threshold conditions easier to satisfy, but also changes the full Breit--Wheeler function entering the width and the explicit factor $\varepsilon _{ i }  ^{ -2 }$. Varying the intensity affects the Bessel functions, the effective mass, and the distribution normalization. The maximum of $Z$ therefore need not occur at the highest field strength. At fixed $\varepsilon _{ i }$, varying $\eta$ also changes the laboratory energy $E_{ i }  =\varepsilon _{ i }  \omega _{ BW }$.

For $\varepsilon _{ i }  =0.15$ and $\eta =1.2$, we obtain $Z\simeq 0.0131712$. Summing twenty harmonics at each vertex gives approximately $93.8\%$ of this value, while forty harmonics give approximately $99.97\%$. Thus, the few most prominent partial curves do not exhaust the total rate. High harmonics make a substantial cumulative contribution even when each is individually small. This is important when reconstructing the total rate from energy distributions.

Figure 12 shows the total resonant rate $H=W/\omega _{ BW }$ as a function of the laboratory initial-electron energy and intensity for $\omega =1.55$ eV and $\theta _{ i }  =162.5  ^{ \circ  }$. Over $8.25\le E_{ i }  \le 16.5$ GeV and $0.5\le \eta \le 7$, the largest grid value is $H\simeq 2.94\times 10  ^{ -12 }$ at $E_{ i }  =16.5$ GeV and $\eta =7$. This point lies on the boundary of the investigated region. At fixed $E_{ i }$, increasing the field strength enhances multiphoton-transition probabilities, but also increases the effective mass and decreases $\varepsilon _{ i }$. The competition between these factors differs from that in Fig.~\ref{fig11}, where the dimensionless energy is fixed. Figures 11 and 12 therefore represent different physical ways of varying the initial conditions.

\begin{figure}[t]\centering\includegraphics[width=\columnwidth]{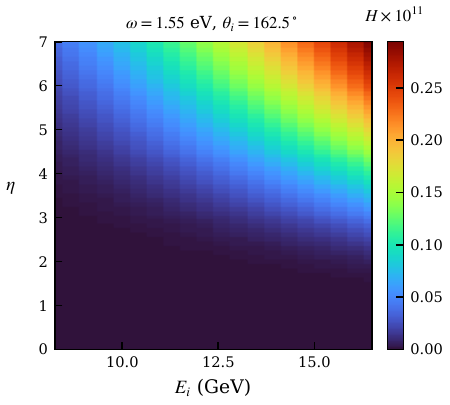}\caption{Total resonant electron-trident rate $H=W/\omega _{ BW }$ from Eq.~\eqref{eq126} for $\omega =1.55$ eV and $\theta _{ i }  =162.5  ^{ \circ  }$.}\label{fig12}\end{figure}
\section{Discussion}

\subsection{Physical connection between resonant trident and sequential pair production}

In an actual collision of a relativistic electron beam with a strong electromagnetic wave, the observed distributions are formed by the nonlinear Compton effect, the nonlinear Breit--Wheeler process, and electron trident pair production. It is therefore necessary to determine the contribution of the resonant region to the final-particle energy distributions. We compare our expressions with the model of Titov et al.~\cite{ref56} and with the LUXE predictions \cite{ref6,ref7}.

In our problem, the on-shell intermediate gamma quantum links the kinematics of the first and second vertices. At a specified Compton-electron energy, its scattering angle is determined by Eq.~\eqref{eq20}, while the intermediate gamma-quantum energy is the difference $\varepsilon _{ \gamma  }  = \left( { \varepsilon _{ i }  -\varepsilon _{ f }   }  \right)$. The Breit--Wheeler electron and positron energies are distributed within the interval \eqref{eq104}. Resonance therefore selects a specific region of the joint energy and angular distribution.

The field duration must be taken into account when comparing results. A monochromatic wave and a finite laser pulse define different physical settings. A quantitative comparison is better justified in the multicycle limit $\omega\tau\gg1$, where $\tau$ is the laboratory pulse duration. For $\omega\tau\sim1$, such a direct comparison is not valid and is not performed here. For a smooth envelope, a large value of this parameter allows rapid oscillations to be averaged and reduces the relative spectral width of the pulse \cite{ref6,ref7,ref56}. The resonant process additionally requires time for the broadened intermediate state to form. Thus, even for $\omega\tau\gg1$, the resonant approximation for a monochromatic wave may be inapplicable to the absolute yield of a finite pulse. For LUXE pulse durations of 25--30 fs and a wavelength of 800 nm, we obtain $\omega\tau\simeq59$--$71$. These parameters satisfy the multicycle condition.

\subsection{Comparison with the two-step trident process}

In the work of Titov et al.~\cite{ref56}, electron trident pair production is described as a sequence of two reactions: the initial electron emits a gamma quantum in the nonlinear Compton effect, and this gamma quantum subsequently produces a pair in the nonlinear Breit--Wheeler process. In our treatment, an analogous two-vertex process occurs when the intermediate gamma quantum goes on a mass shell. Both processes have the same underlying kinematics. Their physical difference is determined by the weights with which intermediate states contribute to the process rate.

In ~\cite{ref56}, the elementary rates are multiplied, and gamma-quantum emission precedes pair creation. A gamma quantum emitted earlier in the pulse has more time to convert. For constant rates, this gives the time-ordering factor $T^2/2$. In our expression, integration over the broadened propagator pole is performed first and produces an inverse-width factor. These two limits correspond to different temporal regimes of the same mechanism involving a real gamma quantum.

In both descriptions, soft intermediate gamma quanta contribute little to pair production. In our full distribution, this is expressed by the ratio $\mathrm P\left(\eta,\varepsilon_\gamma\right)/\mathrm P\left(\eta,\varepsilon_i\right)$, whereas in the convolution of ~\cite{ref56} it is expressed by the conversion probability during the remaining pulse duration. Both positron spectra therefore have interior maxima. The quantitative differences are determined by the chosen resonant normalization, the temporal factors, the averaged resonant profile function, and the collision geometry.

\begin{table*}[t]{\caption{Parameters used for comparison with the LUXE predictions \cite{ref6,ref7}. The energies $E_i$ and $\omega_{BW}$ are in GeV, the field $F$ is in $10^8$ V/cm, and the duration $\tau$ is in fs. The field values refer to a circularly polarized wave.}\label{tab1}}\begin{ruledtabular}\begin{tabular}{lrrrrrr}
Conditions & $E_i$ & $\eta$ & $F$ & $\omega_{BW}$ & $\varepsilon_i$ & $\tau$\\
LUXE & 16.5 & 4 & 5.355 & 2929.77 & $5.63\times10^{-3}$ & 30\\
LUXE & 16.5 & 7 & 9.371 & 8616.98 & $1.91\times10^{-3}$ & 30\\
 &  &  &  &  &  & \\
\end{tabular}\end{ruledtabular}\end{table*}

We convert the distributions derived in Sec.~IV to the same observables used in ~\cite{ref6,ref7,ref56}. Since $E_+=\omega_{BW}\varepsilon_+$, converting Eq.~\eqref{eq123} to a derivative with respect to laboratory energy introduces the Jacobian $1/\omega_{BW}$. This cancels the factor $\omega_{BW}$ in $dW/d\varepsilon_+$. Restoring time in seconds gives

\begin{equation}
\begin{gathered}\mathcal G_{\rm res}=D_\omega\bar\Phi\left(E_+/\omega_{BW}\right), \\ \frac{dN_{\rm res}}{dE_+}=N_eT\mathcal G_{\rm res},\quad\frac{dN}{dx}=E_i\frac{dN}{dE_+}.
\end{gathered}
\label{eq129}
\end{equation}

Here, $\mathcal G_{\rm res}$ is the rate per initial electron, and $dN_{\rm res}/dE_+$ is the number of positrons per unit energy for $N_e$ electrons over a time $T$. For energies in GeV, we use $\hbar=6.58212\times10^{-25}\ \mathrm{GeV\,s}$. The corresponding conversions to the normalized LUXE energy histograms are

\begin{equation}
\begin{gathered}f_{\rm res}\left(E_+\right)=\frac{\mathcal G_{\rm res}\left(E_+\right)}{\int_0^{E_i}\mathcal G_{\rm res}\left(E\right)\,dE}=\frac{\bar\Phi\left(E_+/\omega_{BW}\right)}{\omega_{BW}Z}, \\ F_j=\int_{E_j^-}^{E_j^+}f\left(E\right)\,dE.
\end{gathered}\label{eq130}
\end{equation}

In Eq.~\eqref{eq130}, $f_{\rm res}$ is normalized to unity over the full energy range, and $F_j$ is the fraction of events in the energy interval $[E_j^-,E_j^+]$. The mean density in this interval is $F_j/\Delta E_j$. These transformations convert the resonant rate to the normalization of the LUXE energy histograms. To convert the stationary rate to a pulse yield, we use $T=\tau/\left(1+\cos\theta_{\rm cross}\right)$, the time required to traverse a homogeneous field segment.

We compare with Titov et al.~\cite{ref56} for $E_i=8$, $17.5$, and $45$ GeV, $\eta=1$, 3, and 10, at $\omega=1.33$ eV. For the absolute yields, we use $N_e=6\times10^9$ initial electrons, as in the beam normalization of Fig.~\ref{fig4} in ~\cite{ref56}. Our model retains $\theta_i=162.5^\circ$, the width \eqref{eq90}, and the conversion $\varepsilon_i=E_i/\omega_{BW}$.

For the absolute yields, we consider two multicycle rectangular field segments with laboratory durations $\tau=30$ and $100$ fs. The corresponding values of $\omega\tau/\hbar$ are approximately 60.6 and 202.1, or about 10 and 32 cycles. The time a particle spends within such a segment differs from the laboratory duration: for Titov's head-on geometry, $T_{\mathrm{2step}}=\tau/2$, whereas for our angle, $T_{\rm res}=\tau/\left(1+\cos17.5^\circ\right)$. Thus, for 30 fs we obtain $T_{\mathrm{2step}}=15.0$ fs and $T_{\rm res}=15.36$ fs; for 100 fs, the corresponding times are 50.0 and 51.18 fs. The resonant positron spectrum is given by Eq.~\eqref{eq129}. The two-step process is described by Eq.~(22) of ~\cite{ref56}, and its normalized form is written as follows:
\begin{equation}
    \begin{gathered}I_{\rm 2step}\left(E_+\right)=\int_{E_+}^{E_i}\frac{d\Gamma_{\rm C}}{dE_\gamma}\frac{d\Gamma_{\rm BW}}{dE_+}\,dE_\gamma, \\ \frac{dN_{\rm 2step}}{dE_+}=\frac{N_eT_{\rm 2step}^2}{2}I_{\rm 2step}\left(E_+\right), \\ f_{\rm 2step}\left(E_+\right)=\frac{I_{\rm 2step}\left(E_+\right)}{\int_0^{E_i}I_{\rm 2step}\left(E\right)\,dE}.\end{gathered}
\end{equation}

For the two-step process, we retain the head-on geometry and the lower harmonic-sum limits of Eqs.~(4) and (11) in ~\cite{ref56}. In our case, $\sin^2\left(\theta_i/2\right)=0.97686$. The small geometrical difference is particularly important in the exponentially suppressed spectral tails. For $\eta=1$, 3, and 10, the characteristic energies are $\omega_{BW}=401.964$, $2009.818$, and $20299.162$ GeV, respectively. Thus, increasing the intensity at fixed $E_i$ simultaneously decreases $\varepsilon_i$ and increases the number of significant harmonics.

\begin{figure*}[t]\centering\includegraphics[width=.85\textwidth]{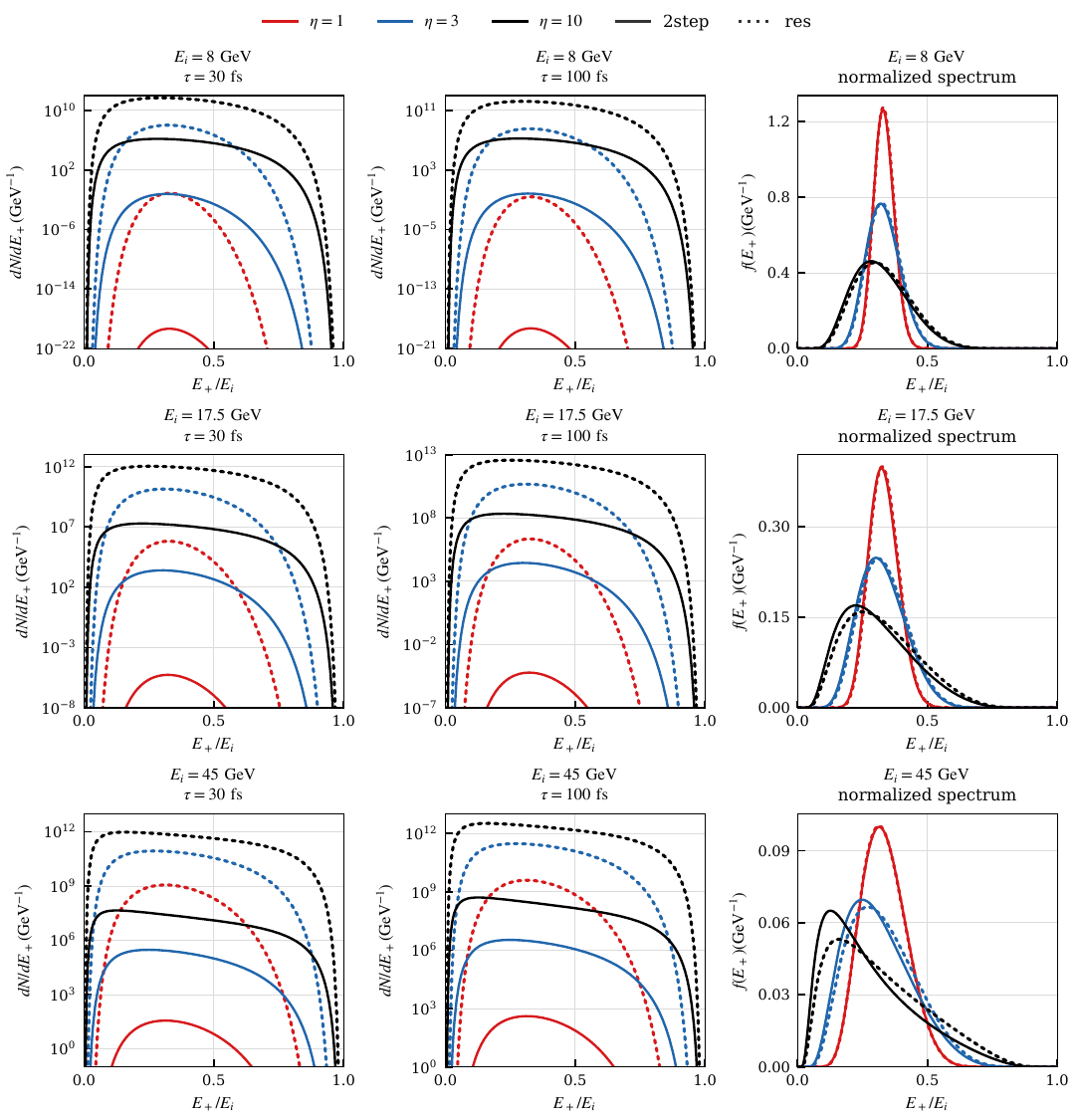}
\caption{Comparison of the resonant positron distribution with the two-step distribution \cite{ref56} for $E_i=8$, $17.5$, and $45$ GeV (rows), and $\eta=1$, 3, and 10 (red, blue, and black). Solid curves represent the two-step process; dotted curves represent the resonant process. The left and middle columns show absolute spectra $dN/dE_+$ for exposures of $\tau=30$ and 100 fs with $N_e=6\times10^9$; the right column shows the normalized density $f\left(E_+\right)$ with unit integral. The field frequency is 1.33 eV, with $\omega\tau\simeq60.6$ and 202.1.}\label{fig13}\end{figure*}

Figure \ref{fig13} presents both comparisons. The left and middle columns show absolute yields for exposures of 30 and 100 fs, while the right column shows functions normalized to unit integral over energy. The solid curves correspond to the two-step expression, and the dotted curves to the resonant process. The normalized curves allow this energy selection to be studied independently of the total number of events.

For $E_i=8$ GeV, the resonant maxima lie at $x\simeq0.330$, $0.323$, and $0.297$ for $\eta=1$, 3, and 10, respectively; the two-step maxima lie at $0.329$, $0.320$, and $0.284$. For $E_i=45$ GeV, the corresponding values are $0.313$, $0.270$, and $0.159$ for the resonant process and $0.314$, $0.249$, and $0.127$ for the two-step process. The close peak positions at low field strength reflect the common sequence of two elementary processes. At higher field strengths, differences in the intermediate-energy weights become more pronounced: the resonant spectrum is somewhat harder than the convolution spectrum. This behavior is affected by $C_{r_1}$, normalization to the full Breit--Wheeler function at $\varepsilon_i$, and the different temporal settings.

Table II shows the different duration dependence of the absolute yields. Increasing the duration from 30 to 100 fs raises the resonant yield by a factor of $10/3$ and the two-step yield by a factor of $100/9$. In the first case, the particle number is proportional to the time multiplying the stationary rate; in the second, integration over two ordered times produces a quadratic time dependence. Thus, the ratio of the absolute curves itself depends on duration. The normalized functions in the right column are independent of these temporal factors.

The largest ratio of the absolute curves occurs for $E_i=8$ GeV, $\eta=1$, and $E_+\simeq3.10$ GeV: approximately $1.60\times10^{18}$ for 30 fs and $4.81\times10^{17}$ for 100 fs. However, the integrated resonant estimates are only $0.0575$ and $0.192$ positrons per bunch. The corresponding total two-step yields are $3.71\times10^{-20}$ and $4.12\times10^{-19}$. The largest relative difference therefore occurs where the absolute convolution signal is extremely small. The absolute estimates increase rapidly with field strength.

\begin{table*}[t]{\caption{Integrated yields $N_{\rm res}$ and $N_{\rm 2step}$ for exposures of 30 and 100 fs per bunch of $N_e=6\times10^9$ electrons, corresponding to Fig.~\ref{fig13}.}\label{tab2}}\begin{ruledtabular}\setlength{\tabcolsep}{3pt}\begin{tabular}{*{8}{>{\centering\arraybackslash}p{\dimexpr\textwidth/8-6pt\relax}}}
{$E_i$, GeV} & {$\eta$} & {$N_{\rm res}^{30}$} & {$N_{\mathrm{2step}}^{30}$} & {$N_{\rm res}^{100}$} & {$N_{\mathrm{2step}}^{100}$} & {$\zeta_{30}$} & {$\zeta_{100}$}\\
{8} & {1} & {$5.75\times10^{-2}$} & {$3.71\times10^{-20}$} & {$1.92\times10^{-1}$} & {$4.12\times10^{-19}$} & {$9.29\times10^{-16}$} & {$3.10\times10^{-15}$}\\
{8} & {3} & {$1.34\times10^{8}$} & {$7.87\times10^{-2}$} & {$4.48\times10^{8}$} & {$8.74\times10^{-1}$} & {$2.18\times10^{-6}$} & {$7.26\times10^{-6}$}\\
{8} & {10} & {$1.08\times10^{12}$} & {$3.24\times10^{6}$} & {$3.60\times10^{12}$} & {$3.60\times10^{7}$} & {$1.60\times10^{-2}$} & {$5.32\times10^{-2}$}\\
{17.5} & {1} & {$1.66\times10^{6}$} & {$1.36\times10^{-5}$} & {$5.54\times10^{6}$} & {$1.51\times10^{-4}$} & {$2.62\times10^{-8}$} & {$8.72\times10^{-8}$}\\
{17.5} & {3} & {$5.71\times10^{10}$} & {$1.02\times10^{4}$} & {$1.90\times10^{11}$} & {$1.13\times10^{5}$} & {$8.73\times10^{-4}$} & {$2.91\times10^{-3}$}\\
{17.5} & {10} & {$6.98\times10^{12}$} & {$1.14\times10^{8}$} & {$2.33\times10^{13}$} & {$1.27\times10^{9}$} & {$9.86\times10^{-2}$} & {$3.29\times10^{-1}$}\\
{45} & {1} & {$1.16\times10^{10}$} & {$3.67\times10^{2}$} & {$3.88\times10^{10}$} & {$4.08\times10^{3}$} & {$1.75\times10^{-4}$} & {$5.83\times10^{-4}$}\\
{45} & {3} & {$1.33\times10^{12}$} & {$4.34\times10^{6}$} & {$4.43\times10^{12}$} & {$4.82\times10^{7}$} & {$1.88\times10^{-2}$} & {$6.27\times10^{-2}$}\\
{45} & {10} & {$1.83\times10^{13}$} & {$7.00\times10^{8}$} & {$6.11\times10^{13}$} & {$7.78\times10^{9}$} & {$3.49\times10^{-1}$} & {$1.16\times10^{0}$}\\
\end{tabular}\end{ruledtabular}\end{table*}

When comparing absolute contributions at the same intermediate energy, the temporal factor contains the ratio $2C_{r_1}T_{\rm res}/\left(\Gamma_\gamma^{\max}T_{\rm 2step}^2\right)$. This relation reveals the physical origin of the difference between the normalized spectra. At a fixed initial energy, the full Breit--Wheeler function entering the chosen width is common to all intermediate energies, while the energy width is inversely proportional to the gamma-quantum energy. Its inverse therefore enhances contributions from states with high intermediate gamma-quantum energies. The two-step process has no such inverse pole denominator. This additional weight makes the distribution somewhat harder, and its effect survives normalization to unit area. The averaged resonant profile function further changes the contribution of events near zero Compton-electron scattering angle.

At a specified positron energy, the integration starts at the gamma-quantum energy sufficient to produce both pair particles. Near the lower boundary, the pair electron would receive too little energy, suppressing the Breit--Wheeler probability. At the opposite boundary, the gamma quantum would have to carry almost all the initial energy, which is suppressed by the Compton process. Competition between these constraints produces a maximum in both models. Increasing the intensity opens many harmonics and broadens the range of accessible intermediate energies; the different weights of these energies change the peak position and the fraction in the hard tail.

\subsection{Comparison with the LUXE predictions}

\begin{figure*}[t]\centering\includegraphics[width=\textwidth]{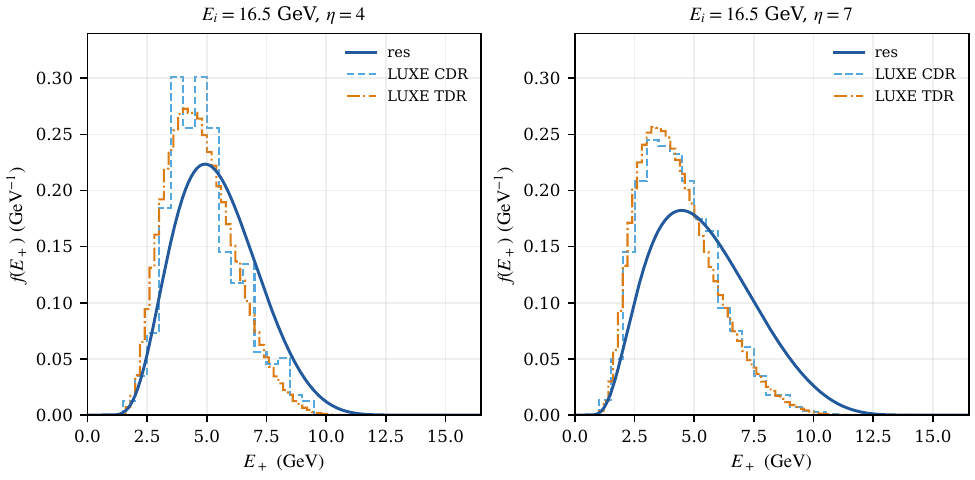}\caption{Normalized positron spectra for the resonant process in a monochromatic field, Eq.~\eqref{eq130}, and the LUXE simulations presented in the CDR \cite{ref6} and TDR \cite{ref7}, for $E_i=16.5$ GeV and $\eta=4$, 7. All curves are shown as probability densities $f\left(E_+\right)$ in $\mathrm{GeV}^{-1}$, normalized to unit integral.}\label{fig15}\end{figure*}

Figure \ref{fig15} shows the normalized LUXE spectra \cite{ref6,ref7}. This representation corresponds to the published event fractions in the energy intervals of the CDR and TDR. Under LUXE conditions, the strong field makes high-order harmonic contributions important at both vertices.

For the densities shown in Fig.~\ref{fig15}, the resonant maximum at $\eta=4$ lies near $4.95$ GeV and equals $0.224\ \mathrm{GeV}^{-1}$. The maximum CDR and TDR densities are approximately $0.301$ and $0.273\ \mathrm{GeV}^{-1}$ at $3.75$ and $4.10$ GeV. At $\eta=7$, the resonant maximum shifts to $4.46$ GeV and decreases to $0.182\ \mathrm{GeV}^{-1}$; the CDR and TDR maxima lie at $3.25$ and $3.30$ GeV and equal $0.245$ and $0.257\ \mathrm{GeV}^{-1}$. Thus, in all cases, the distributions have comparable normalized peak heights and an interior maximum, but the resonant distribution is somewhat broader and harder.

\begin{table*}[t]\footnotesize{\caption{Comparison of densities $f$ in $\mathrm{GeV}^{-1}$ normalized to unit integral. $E_{\rm peak}^{\rm ref}$ is the energy of the maximum density in the LUXE calculations; $R_{\rm peak}$ is the ratio of the resonant and LUXE densities at that energy. The last column gives the minimum and maximum density ratios and their energies in GeV.}\label{tab3}}\begin{ruledtabular}\begin{tabular}{lrrrrr}
Source & $E_{\rm peak}^{\rm ref}$ & $S_{\rm ref}$ & $S_{\rm res}$ & $R_{\rm peak}$ & $\begin{gathered}R_{\min}\ \left(E\right) \\ R_{\max}\ \left(E\right)\end{gathered}$\\
CDR, $\eta=4$ & 3.75 & $3.01\times10^{-1}$ & $1.76\times10^{-1}$ & $5.85\times10^{-1}$ & $\begin{gathered}5.85\times10^{-1}\ \left(3.75\right) \\ 2.48\times10^{0}\ \left(8.75\right)\end{gathered}$\\
TDR, $\eta=4$ & 4.10 & $2.73\times10^{-1}$ & $2.00\times10^{-1}$ & $7.35\times10^{-1}$ & $\begin{gathered}5.59\times10^{-1}\ \left(2.70\right) \\ 1.31\times10^{2}\ \left(10.90\right)\end{gathered}$\\
CDR, $\eta=7$ & 3.25 & $2.45\times10^{-1}$ & $1.53\times10^{-1}$ & $6.22\times10^{-1}$ & $\begin{gathered}5.47\times10^{-1}\ \left(2.25\right) \\ 1.22\times10^{1}\ \left(10.75\right)\end{gathered}$\\
TDR, $\eta=7$ & 3.30 & $2.57\times10^{-1}$ & $1.56\times10^{-1}$ & $6.06\times10^{-1}$ & $\begin{gathered}4.90\times10^{-1}\ \left(2.30\right) \\ 1.15\times10^{3}\ \left(11.70\right)\end{gathered}$\\
\end{tabular}\end{ruledtabular}\end{table*}

The mean positron energy in our normalized spectrum is $5.47$ GeV at $\eta=4$ and $5.42$ GeV at $\eta=7$. The corresponding CDR values are $4.91$ and $4.40$ GeV, and the TDR values are $4.75$ and $4.29$ GeV. The interval containing the central $90\%$ of our distribution broadens from approximately $2.89$--$8.54$ GeV to $2.36$--$9.26$ GeV. Thus, increasing the field strength shifts the maximum toward lower energy.

In the energy intervals containing the design maxima, the mean resonant densities are approximately $0.585$ and $0.735$ of the CDR and TDR values at $\eta=4$, and approximately $0.622$ and $0.606$ at $\eta=7$. The normalized shape therefore does not exhibit a many-orders-of-magnitude enhancement in the main peak region. The largest discrepancy occurs at high positron energies, where the CDR and TDR event fractions are small. For the TDR, for example, the ratios reach approximately $131$ at $10.9$ GeV and $1.15\times10^3$ at $11.7$ GeV.

Pulse inhomogeneity smooths the harmonic boundaries because different parts of the bunch experience different fields \cite{ref6}. For the pair particles, the symmetry \eqref{eq105} preserves equality of the electron and positron distributions under identical selection conditions. However, the LUXE electron channel is dominated by Compton electrons, against which the pair electrons are difficult to isolate \cite{ref7}. The positron spectrum and independent monitoring of Compton radiation are therefore the most accessible observables for predicting and observing the resonance.

A more adequate treatment of this resonant process in an experiment requires extending the proposed methods for calculating resonant process rates to external fields of finite duration.

\section{Conclusions}

We have investigated the resonant electron trident process in a strong circularly polarized monochromatic electromagnetic wave for unequal electron and positron energies in the produced pair. Under resonant conditions, the intermediate gamma quantum goes on a mass shell. The original process, which is of second order in the fine-structure constant, then effectively factorizes into two first-order processes: the nonlinear Compton effect at the first vertex and the nonlinear Breit--Wheeler process at the second. We have derived analytical relations for the resonant energies and angles of the final particles, the allowed energy regions, and the threshold numbers of absorbed wave photons.

We have obtained the resonant rate distribution in the Compton-electron and Breit--Wheeler positron energies. Accounting for both positron-energy branches, we have integrated over phase space and derived the Compton and Breit--Wheeler spectra and the total process rate. The distribution is symmetric under interchange of the pair electron and positron energies. Consequently, the Breit--Wheeler electron and positron spectra coincide for identical final-state selection conditions, whereas the Compton spectrum is determined by the first-vertex kinematics.

Integration of the resonant profile over the physical angular region yields the averaged resonant profile function $C_{r_1}$, Eq.~\eqref{eq96}. This function equals one-half at zero resonant Compton-electron emission angle and tends to unity for $\delta_{f,\mathrm{res}}^2\gg\Upsilon_\gamma$. It therefore accounts for the part of the resonant profile within the allowed angular region. Choosing the width at the maximum possible intermediate gamma-quantum energy introduces a ratio of full Breit--Wheeler functions into the Compton distribution. The dependence on the pair-production probability thus survives summation over the second vertex and suppresses contributions from soft intermediate gamma quanta.

The energy distributions have maxima whose values and corresponding energies are determined jointly by both vertices and the averaged resonant profile function. For $\varepsilon_i=0.15$ and $\eta=1.2$, we obtain $Z\simeq0.0131712$; the Compton and positron spectra peak at $\varepsilon_f\simeq0.0431$ and $\varepsilon_+\simeq0.0441$. High pair-production harmonics play a substantial role in the total rate. The Compton spectrum of the trident process differs from the single-vertex nonlinear Compton effect because the intermediate gamma quantum must have sufficient energy to produce a pair. At the Compton-distribution maximum for the stated parameters, the resonant rate exceeds the corresponding single-vertex rate by approximately $6.98\times10^3$.

Comparison with the two-step process of Titov et al.~\cite{ref56} has been performed using both normalized spectral shapes and absolute yields for exposures of 30 and 100 fs. The two descriptions share a common kinematic basis, but the resonant width and averaged resonant profile function modify the intermediate-state weights. Thus, the similarity of the normalized shapes at low field strength coexists with differences in their height, width, and hard spectral region at higher field strengths. In the absolute comparison, the resonant distributions can exceed the corresponding two-step distributions by several orders of magnitude. The enhancement also depends on the interaction time: the stationary resonant estimate and the two-step pulse yield have different time dependences.

Comparison with the LUXE design distributions \cite{ref6,ref7} shows comparable normalized peak heights and a harder positron spectrum for the resonant process. The derived energy and angular correlations can be used to select final-particle detection regions and to test the resonant mechanism in electron--laser experiments.

Quantitative application of the monochromatic model to a pulsed field requires both the multicycle condition $\omega\tau\gg1$ and formation of the naturally broadened resonance during the interaction time. These conditions are independent. The absolute resonant yields considered here are qualitative estimates within the stationary model. Predicting the absolute yield in an actual experiment requires the finite pulse duration and envelope to be taken into account.

\end{document}